\documentclass[12pt]{article}

\usepackage{graphicx}
\usepackage{xcolor}
\usepackage{amsthm,amsmath,indentfirst,amssymb}
\usepackage{algorithm,float}
\usepackage{hyperref}
\hypersetup{hidelinks}
\usepackage{cite}
\usepackage{tikz}
\usetikzlibrary{patterns,positioning}
\usepackage{algpseudocode}

\newtheorem{lemma}{Lemma}[section]
\newtheorem{theorem}[lemma]{Theorem}

\newtheorem{conj}{Conjecture}

\newtheorem{definition}[lemma]{Definition}

\begin{document}
  \title{The Budgeted Forest with Penalties on Components Problem and Its Application to Sweep Coverage}
  \author{Wei Liang$^1$, Zhao Zhang$^2$\thanks{Corresponding author: hxhzz@sina.com}\\
	\small $^1$College of Computer Science and Technology, Zhejiang Normal University,\\
	\small Jinhua, Zhejiang, China\\
	\small$^2$College of Mathematics, Zhejiang Normal University, Jinhua, Zhejiang, China\\
         }
	\date{}
	\maketitle

\begin{abstract}
We study the \emph{budgeted forest with penalties on components} (BFPC) problem: find a forest $F$ spanning as many vertices as possible subject to $\mathrm{cost}(F)=c(F)+\lambda\omega(F)\le B$, where $c(F)$ is its edge cost and $\omega(F)$ its number of components. We establish NP-hardness and a cost-preserving reduction to a special rooted budgeted minimum spanning tree instance. We first show that edges more expensive than the component penalty can be discarded without loss. We develop a cut-based relaxation and a truncated parameterized primal--dual framework, analyze affine event times and isolated pairwise tight events, and give recursive critical-set search and Pick procedures for constructing feasible forests. A deactivated ancestor of the critical historical set certifies zero residual potential for the vertex removed by Pick. An over-budget auxiliary forest differing by one leaf from a feasible output is retained for the coverage analysis. A BFPC 2-approximation, if proved, would imply a $(3,1/2)$-bicriteria approximation for maximum sweep coverage. Synchronization at non-isolated crossings, polynomial threshold localization, and the BFPC approximation guarantee remain open.

\end{abstract}

\section{Introduction}
The budgeted minimum spanning tree (BMST) problem seeks a tree covering as many vertices as possible within a given edge-cost budget. In applications such as sensor deployment, several disconnected groups may be preferable, but each group incurs an activation cost. This motivates BFPC, which budgets both edges and components.

An auxiliary root reduces BFPC to a special rooted BMST instance. Nevertheless, an optimal BFPC solution may have many components, while single-tree primal--dual analyses do not directly apply. Moreover, the rooted 2-approximation claim of Paul et al.~\cite{PaulEtAl2020} was withdrawn in their erratum~\cite{PaulEtAl2023Erratum}. We therefore separate the provable structural and feasibility properties of our method from the still-open approximation analysis.

\subsection{Related Work}
\paragraph{Budgeted tree problems.}
The most directly related model is the \emph{budgeted minimum spanning tree}
(BMST), which maximizes the number of vertices spanned by a tree under a
bound on its edge cost. The budgeted prize-collecting MST formulation
studied by Paul et al.~\cite{PaulEtAl2020} also allows vertex penalties
in the budget. Their parameterized primal--dual method first searches
for a critical value of the budget multiplier and then uses a picking
procedure to obtain a tree just within budget. It provides a
$2$-approximation for the \emph{unrooted} setting, improving the earlier
$3+\varepsilon$ guarantee. Importantly, the subsequent erratum
\cite{PaulEtAl2023Erratum} preserves the unrooted guarantee but shows
that the claimed rooted version has no finite approximation guarantee.
This distinction matters here: BFPC admits a cost-preserving auxiliary-root
reduction, but that reduction does not supply a rooted $2$-approximation.
Unlike BMST, moreover, BFPC may optimally retain many components, and
the serving cost accounts for their activation penalties.

\paragraph{The $k$-minimum spanning tree problem.}
The $k$-MST problem minimizes the cost of a \emph{single} tree spanning
at least $k$ vertices. Primal--dual and Lagrangian-relaxation approaches
were developed by Chudak, Roughgarden, and Williamson
\cite{ChudakRoughgardenWilliamson2004}, while Arora and Karakostas
\cite{AroraKarakostas2006} gave a $(2+\varepsilon)$-approximation.
Garg~\cite{Garg2005} subsequently obtained a $2$-approximation.
These methods motivate partial-spanning constructions and threshold
searches. Nevertheless, a minimum-cost cardinality requirement and a
maximum-coverage budget constraint are different objectives; the
$k$-MST guarantee cannot simply be transferred to BFPC, particularly
when the optimal solution has multiple components.

\paragraph{Prize-collecting Steiner tree.}
In the prize-collecting Steiner tree (PCST) problem, edge costs are
balanced against penalties of \emph{unspanned vertices}, rather than
penalties for the number of connected components. The primal--dual
framework of Goemans and Williamson~\cite{GoemansWilliamson1995}
gives a $2$-approximation. Archer et al.~\cite{ArcherEtAl2011}
improved the factor below $1.9672$, and Ahmadi et al.
\cite{AhmadiEtAl2024PCST} obtained a $1.7994$-approximation.
These developments illustrate the strength of dual growth, pruning,
and refined solution selection, but PCST still returns a single tree
and penalizes excluded vertices, unlike BFPC.

\paragraph{Prize-collecting forest problems.}
Prize-collecting Steiner forest and generalized Steiner forest
models relax connectivity demands by paying penalties for those left
unsatisfied. Hajiaghayi and Jain~\cite{HajiaghayiJain2006} developed
a primal--dual $3$-approximation for prize-collecting generalized
Steiner tree; Sharma, Swamy, and Williamson~\cite{SharmaSwamyWilliamson2007}
gave a $2.54$-approximation within a broader constrained-forest model
with submodular penalty functions. A more recent $2$-approximation for prize-collecting Steiner forest
was obtained by Ahmadi et al.~\cite{AhmadiEtAl2025PCF}. For a different fixed-component model,
Liang, Tang, and Zhang~\cite{LiangTangZhang2026} developed a
$2$-approximation for the \emph{unrooted prize-collecting forest with
$K$ components} (URPCF$_K$) using rootless growing and pruning.
That model minimizes edge cost plus penalties of omitted vertices
subject to exactly $K$ components. In contrast, BFPC maximizes
coverage under a hard budget and charges $\lambda$ \emph{per retained
component}, with no prescribed component count. Thus neither the
forest prize-collecting guarantees nor the single-tree budgeted
analysis directly imply a BFPC approximation ratio.

\subsection{Our Contributions}
In this paper, we formulate BFPC and investigate a truncated, parameterized primal--dual framework. Our contributions are summarized as follows:
\begin{itemize}
\item \textbf{Problem complexity and structural reductions.} We establish the NP-hardness of BFPC by a reduction from BMST, give a cost-preserving reduction to a special rooted BMST instance, and prove that deleting all edges with $c(e)>\lambda$ preserves the optimum number of covered vertices. Hence, we may assume $c(e)\le\lambda$ throughout the subsequent analysis.

\item \textbf{LP relaxation and truncated primal--dual growth.} We formulate a cut-based LP relaxation and derive its dual for BFPC with at least two components. Based on this upper-bounding relaxation, we develop a truncated, parameterized dual-growth procedure. We characterize the component-cap by $\max_{v\in V}d_v$ and prove that $\max_{v\in V}d_v=t$ as long as an active component remains, yielding a direct cap test and an explicit remaining-growth horizon.

\item \textbf{Parameter dependence and event structure.} For any fixed event history, we prove that the dual variables and candidate next-event times are affine in the budget multiplier $\beta$. Under the assumptions of the budget-crossing lemma, we establish the existence of a budget-crossing parameter, without claiming a polynomial-time procedure for locating it. We also analyze the five local pairwise event types---edge--edge, edge--deactivation, deactivation--deactivation, edge--cap, and deactivation--cap---and prove that the two perturbed runs have the same limiting dual vector across an isolated pairwise crossing. Non-isolated crossings are not covered.

\item \textbf{Critical historical components and feasible-forest construction.} We give casewise procedures, including a recursive search, to locate a critical historical set $S_t$ inside a previously deactivated component $D$; $S_t$ need not have been inactive when it was formed. We adapt the Pick routine of Paul et al. to produce a feasible forest $F_{\mathrm{pick}}=\widehat F-\hat v$ and its over-budget witness $\widehat F$, where $\hat v$ is the final leaf removed by Pick. Since every vertex in a deactivated component has zero residual potential, $S_t\subseteq D$ implies $\mu_{\hat v}=0$. This gives a structural ingredient for dual coverage, but does not complete the global dual-fitting argument.

\item \textbf{Application to maximum sweep coverage.} We prove a conditional result: if BFPC has a polynomial-time 2-approximation, then the proposed grouping-and-allocation procedure is a polynomial-time $(3,1/2)$-bicriteria approximation for maximum sweep coverage.
\end{itemize}
The paper does not establish polynomial-time threshold localization, synchronization at non-isolated crossings, or a 2-approximation guarantee for BFPC; completing the global dual-fitting analysis remains open.

The remainder of this paper is organized as follows. Section~\ref{sec:prelim} presents the problem definition and preliminary concepts. Section~\ref{sec:algorithm} gives the linear-programming relaxation, the algorithms, and the threshold and event-structure analysis. Section~\ref{sec003} studies the application to maximum sweep coverage. The final section concludes the paper.

\section{Problem Formulation and Preliminaries}\label{sec:prelim}
\begin{definition}[Budgeted Forest with Penalties on Components (BFPC)]\label{def1204-1}
\normalfont
We are given an edge-weighted graph $G=(V,E,c)$, where $c:E\to\mathbb{R}_{\geq0}$ is an edge-cost function, a budget $B>0$, and a component penalty $\lambda>0$. For any forest $F$, let $c(F)=\sum_{e\in E(F)}c(e)$ and let $\omega(F)$ denote the number of connected components of $F$. The \emph{serving cost} of $F$ is defined as
\[
\mathrm{cost}(F)=c(F)+\lambda\cdot\omega(F).
\]
We allow the empty forest, with $\omega(\emptyset)=0$ and
$\mathrm{cost}(\emptyset)=0$. Let $\mathcal{F}_B=\{F:\mathrm{cost}(F)\le B\}$ denote the \emph{family} of feasible forests; the objective is to maximize $|V(F)|$ over $F\in\mathcal{F}_B$. Isolated vertices count as components. We write $F+e$ for adding an edge (and any new endpoint), $F-v$ for deleting a vertex and its incident edges, and $F-T$ for deleting a component or subtree $T$ in the stated context. Throughout, $F$ (with suitable subscripts or superscripts) denotes a \emph{forest}, whereas calligraphic letters denote families or collections.
\end{definition}

For $r\ge1$, an \emph{$r$-approximation} for a maximization problem returns a solution of value at least $1/r$ times optimum.

\begin{lemma}[Edge-cost reduction]\label{lem:edge-cost-reduction}
Without loss of generality, every edge used by the BFPC algorithms may be assumed to satisfy $c(e)\le\lambda$. More precisely, deleting all edges with $c(e)>\lambda$ from the input graph preserves the optimum number of covered vertices.
\end{lemma}
\begin{proof}
Let $F$ be a feasible forest containing an edge $e$ with $c(e)>\lambda$. Since $F$ is acyclic, deleting $e$ and retaining all its vertices produces a forest $F'=F-e$ with $V(F')=V(F)$ and $\omega(F')=\omega(F)+1$. Consequently,
\[
 \mathrm{cost}(F')=\mathrm{cost}(F)-c(e)+\lambda<\mathrm{cost}(F)\le B.
\]
Repeating this operation removes all such edges without losing any covered vertex. Conversely, every forest in the reduced graph is also a forest in the original graph. Hence the two instances have the same optimum coverage.
\end{proof}
In the remainder of the paper, $G$ denotes this preprocessed graph, with edge set $E_{\lambda}=\{e\in E:c(e)\le\lambda\}$ (relabelled $E$). In particular, for any edge $e$ joining \emph{two different components already present} in a forest $F$,
\begin{equation}\label{eq:join-cost}
 \mathrm{cost}(F+e)-\mathrm{cost}(F)=c(e)-\lambda\le0.
\end{equation}
This identity concerns a single connecting edge; a path introduced together with previously unspanned vertices must be evaluated by its full serving cost. All subsequent LPs and their duals are understood for the preprocessed graph.

\section{Primal--Dual Framework for BFPC}\label{sec:algorithm}
This section examines a parameterized primal-dual framework for BFPC. We first discuss its nontriviality, then present the relaxation and the growth procedure. We separate the growth and pruning algorithms from the threshold and critical-event analysis.

\subsection{Problem Reduction and the LP Relaxation}
The BFPC problem is NP-hard, as it generalizes the BMST problem. Given a BMST instance with budget $B_0$, setting $\lambda=B_0+1$ and $B=2B_0+1$ ensures that any nonempty feasible forest contains exactly one component, thereby recovering the original BMST instance.

The auxiliary-root reduction below is cost preserving, but does not imply a 2-approximation: the rooted guarantee of Paul et al.~\cite{PaulEtAl2020} was retracted~\cite{PaulEtAl2023Erratum}. Also, an optimal BFPC forest can have $\Theta(n)$ components, so a dual bound based on one laminar set containing an optimal tree does not extend directly to the disconnected case.

\begin{lemma}\label{lem:root-reduction}
Every BFPC instance can be transformed in polynomial time into an RBMST instance whose feasible rooted trees correspond, with equal serving cost and equal numbers of covered original vertices, to feasible BFPC forests.
\end{lemma}
\begin{proof}
Introduce a new vertex $r$ and an edge $(r,v)$ of cost $\lambda$ for each $v\in V$. Given a forest $F$ with components $T_1,\ldots,T_q$, connect $r$ to one arbitrary vertex of each $T_i$. The resulting graph is a tree containing $r$ with edge cost $c(F)+q\lambda=\mathrm{cost}(F)$. Conversely, removing $r$ and its incident edges from any rooted tree yields a forest $F$ with $\omega(F)=\deg_T(r)$ and $\mathrm{cost}(F)=c'(T)$. In either direction, the number of covered original vertices is unchanged.
\end{proof}

\paragraph{An LP formulation.}
For each edge $e\in E$ and vertex $v\in V$, let $x_e$ and $x_v$
indicate whether $e$ is selected and $v$ is spanned, respectively.
For each nonempty set $S\subseteq V$, we introduce a binary variable
$z_S$ to mark a component. Denote by $\delta(S)$ the set of edges
having exactly one endpoint in $S$. Every feasible BFPC forest induces
a feasible solution to the following integer program:
\begin{align}
\max\quad &\sum_{v\in V}x_v \label{lp-1}\\
\text{s.t.}\quad
&\sum_{e\in\delta(S)}x_e+
  \sum_{\varnothing\ne T\subseteq S}z_T\ge x_v,
  &&\forall\,v\in S\subseteq V,\nonumber\\
&\sum_{e\in E}c_ex_e+
  \lambda\sum_{\varnothing\ne S\subseteq V}z_S\le B,\nonumber\\
&\sum_{\varnothing\ne S\subseteq V}z_S\ge1,\nonumber\\
&x_e,x_v,z_S\in\{0,1\}.\nonumber
\end{align}
Here $z_S=1$ for each component vertex set $S$ of a given forest,
and all other markers are zero. The first constraint ensures that,
for any selected vertex $v$ and set $S$ containing $v$, either an edge
of the forest crosses $\delta(S)$ or a component marker is contained
in $S$. The second constraint bounds the serving cost, and the third
requires at least one component. These constraints are necessary for
a forest, but they do not force the selected markers to coincide with
the actual connected components. We therefore use \eqref{lp-1} as an
upper-bounding formulation, rather than claiming that it is an exact
integer formulation of BFPC.

As in the truncated construction, we consider the auxiliary problem
BFPC$_{\ge2}$, in which the forest is required to have at least two
components. Its corresponding integer program is obtained by
replacing the third constraint of \eqref{lp-1} with
\begin{equation}\label{lp-2}
  \sum_{\varnothing\ne S\subseteq V}z_S\ge2.
\end{equation}
Relaxing integrality, and retaining the upper bounds on $x_v$,
yields the following linear program:
\begin{align}
\max\quad &\sum_{v\in V}x_v \label{lp-3}\\
\text{s.t.}\quad
&\sum_{e\in\delta(S)}x_e+
  \sum_{\varnothing\ne T\subseteq S}z_T\ge x_v,
  &&\forall\,v\in S\subseteq V,\nonumber\\
&\sum_{e\in E}c_ex_e+
  \lambda\sum_{\varnothing\ne S\subseteq V}z_S\le B,\nonumber\\
&\sum_{\varnothing\ne S\subseteq V}z_S\ge2,\nonumber\\
&x_e,z_S\ge0,\quad 0\le x_v\le1.\nonumber
\end{align}
Every feasible BFPC$_{\ge2}$ forest induces a feasible solution to
\eqref{lp-3}, so its optimal value is bounded above by that of
\eqref{lp-3}. The dual program is
\begin{align}
\min\quad &B\beta-2\alpha+\sum_{v\in V}\mu_v \label{dual-1}\\
\text{s.t.}\quad
&\sum_{S:e\in\delta(S)}\sum_{v\in S}y_{v,S}
  \le\beta c_e, &&\forall\,e\in E,\nonumber\\
&\sum_{S:v\in S}y_{v,S}+\mu_v\ge1,
  &&\forall\,v\in V,\nonumber\\
&\sum_{S:T\subseteq S}\sum_{v\in S}y_{v,S}+\alpha
  \le\lambda\beta,
  &&\forall\,\varnothing\ne T\subseteq V,\nonumber\\
&y_{v,S},\mu_v,\alpha,\beta\ge0.\nonumber
\end{align}
The variables $y_{v,S}$ are indexed by pairs $(v,S)$ with $v\in S$.
For a fixed $\beta\ge0$, we construct nonnegative $y_{v,S}$ by
maintaining the following inequalities:
\begin{align}
&\sum_{S:v\in S}y_{v,S}\le1,
&&\forall\,v\in V,\label{eq0430-1}\\
&\sum_{S:e\in\delta(S)}\sum_{v\in S}y_{v,S}
  \le\beta c_e,
&&\forall\,e\in E,\label{eq0430-2}\\
&\sum_{S:T\subseteq S}\sum_{v\in S}y_{v,S}+\alpha
  \le\lambda\beta,
&&\forall\,\varnothing\ne T\subseteq V.\label{eq0430-3}
\end{align}
We call \eqref{eq0430-1} a $v$\emph{-constraint},
\eqref{eq0430-2} an $e$\emph{-constraint}, and
\eqref{eq0430-3} a \emph{component-constraint}.
A vertex or edge is called \emph{tight} when the corresponding
$v$- or $e$-constraint holds with equality. Note that
\eqref{eq0430-1} is an auxiliary upper bound used during growth:
setting
\begin{equation}\label{eq:bfpc-mu}
\mu_v=1-\sum_{S:v\in S}y_{v,S}\ge0
\end{equation}
makes the vertex constraint of \eqref{dual-1} hold with equality.

\subsection{Truncated Growth and Pruning}\label{sec:growth}\paragraph{Truncated-Parameterized-Growth-Phase.}
Growth maintains a spanning forest $F_{\mathrm g}=(V,E_{\mathrm g})$,
its current-component family $\mathcal C$, and the laminar family
$\mathcal L$ of all historical component sets. We identify a component
with its vertex set. Initially, $E_{\mathrm g}=\emptyset$ and
$\mathcal C=\mathcal L=\{\{v\}:v\in V\}$. Each vertex $v$ has
initial potential $\gamma_v^{(0)}=1$, and all dual variables are zero.
Although there are exponentially many pairs $(v,S)$ with $v\in S$,
only variables with $S\in\mathcal L$ may become positive; all others
remain implicitly zero. Since each edge addition merges two current
components, $|\mathcal L|\le2|V|-1$, and at most $O(|V|^2)$ dual
variables need to be maintained.

The \emph{residual potential} of $v$ and the residual potential of a
current component $S$ are, respectively,
\begin{equation}\label{eq:bfpc-residual}
\gamma_v=1-\sum_{S:v\in S}y_{v,S},\qquad
\gamma(S)=\sum_{v\in S}\gamma_v.
\end{equation}
Each current component $S\in\mathcal C$ has an activity indicator
$a_S\in\{0,1\}$ and is called \emph{active} if $a_S=1$ and
\emph{inactive} otherwise. Initially, all singleton components are
active. We write
\[
\mathcal A=\{S\in\mathcal C:a_S=1\},\qquad Q=|\mathcal A|.
\]
An active component $S$ with $\gamma(S)=0$ is due for deactivation
and must be processed before any further positive-duration growth,
unless a terminal condition has been reached. We use the following
perturbation-based event order. The component-cap is terminal and has
priority over all structural events. Before the cap, an eligible
edge-tight event is processed before a simultaneous vertex event. After each zero-time operation, the current
components and edge eligibility are updated. If $Q=|\mathcal A|$
falls to two, growth terminates immediately and no further tied
structural event is processed. Thus a run may terminate with
zero-potential components still marked active; their deactivation
events are not processed after termination.

Fix a total order $\prec$ on $V$ before starting the algorithm. In each
continuous growth step, each active component $S$ independently chooses
its representative
\[
r(S)=\min_{\prec}\{v\in S:\gamma_v>0\}.
\]
The representative is chosen before the next event is determined and
is independent of the event type. The variable $y_{r(S),S}$ increases
at unit rate, while $\gamma_{r(S)}$ decreases at the same rate. When a
$v$-constraint becomes tight, the corresponding vertex is frozen,
meaning that none of its dual variables can be increased further.
The current component containing that vertex need not be
deactivated if another vertex still has positive residual potential.
If an eligible edge-tight event coincides with this vertex event, the
edge is processed first; the vertex is then frozen in the updated
component. When an eligible $e$-constraint becomes tight, the corresponding edge
is added to $F_{\mathrm g}$, merging its two current components. An edge is
\emph{eligible} if its endpoints lie in distinct current components
and at least one of these components is active. In particular,
active--inactive edges are eligible, whereas inactive--inactive
edges are not.

The growth is \emph{truncated} when either a component-constraint
becomes tight or at most two active components remain. The
component-constraint is a stopping bound, not a structural event.
In its original component-constraint form, the stopping rule is
\begin{equation}\label{eq:bfpc-growth-stop}
\max_{\varnothing\ne T\subseteq V}
\left\{\sum_{S:T\subseteq S}\sum_{u\in S}y_{u,S}\right\}
=\lambda\beta,
\quad\text{or}\quad |\mathcal A|\le2.
\end{equation}
The equivalent compact cap test used in Algorithm~\ref{algo1} is
justified by Lemma~\ref{lem:bfpc-component-detection} below.
The term \emph{truncated} refers to stopping as soon as only two
active components remain, rather than continuing the growth until
all components become inactive. The first stopping condition must
also be checked, because the component-constraints impose a limit on
the amount of dual growth.

Define
\begin{equation}\label{eq:bfpc-d-def}
Y_S=\sum_{u\in S}y_{u,S},\qquad
 d_v=\sum_{S:v\in S}Y_S.
\end{equation}
Despite the exponential number of component-constraints, their first
tightness can be detected in polynomial time.

\begin{lemma}\label{lem:bfpc-component-detection}
For nonnegative dual variables $y_{v,S}$, we have
\begin{equation}\label{eq:bfpc-component-max}
\max_{\varnothing\ne T\subseteq V}
\left\{\sum_{S:T\subseteq S}\sum_{u\in S}y_{u,S}\right\}
=\max_{v\in V}d_v.
\end{equation}
Consequently, for $\alpha=0$, all component-constraints hold if and
only if $d_v\le\lambda\beta$ for every $v\in V$. During growth,
the first tight component-constraint can be detected in
$O(|V|)$ time per iteration, given the maintained values $d_v$.
\end{lemma}
\begin{proof}
Fix any nonempty $T\subseteq V$ and choose $v\in T$. Since
$T\subseteq S$ implies $v\in S$ and $Y_S\ge0$, we have
\[
\sum_{S:T\subseteq S}Y_S
\le\sum_{S:v\in S}Y_S=d_v
\le\max_{u\in V}d_u.
\]
Conversely, taking $T=\{v\}$ yields
$\sum_{S:T\subseteq S}Y_S=d_v$. Taking the maximum over all
nonempty $T$ proves \eqref{eq:bfpc-component-max}.

During each continuous growth step, $Y_S$ increases at unit rate
for each active current component $S$, while the other $Y_S$ values
remain unchanged. Consequently, $d_v$ increases at unit rate if
the current component of $v$ is active, and remains unchanged
otherwise. These quantities can be maintained in polynomial time; the next
lemma gives the exact component-cap stopping time.
\end{proof}

\begin{lemma}[Component-cap horizon]\label{lem:cap-horizon}
Let $t$ be the accumulated continuous-growth time.  As long as the
procedure has an active component, $\max_{v\in V}d_v=t$.
Consequently, the component-cap is reached exactly at $t=\lambda\beta$.
\end{lemma}
\begin{proof}
Since a vertex belongs to at most one active current component at a
time, $d_v$ grows at rate at most one. Thus $d_v\le t$.
Each current active component has an ancestral singleton whose
activity has never been interrupted: an active component merged with
an inactive one remains active, whereas two inactive components never
merge. For that singleton vertex $v$, $d_v$ has increased at unit
rate at every continuous-growth step since time zero, hence $d_v=t$.
Therefore $\max_vd_v=t$.\qedhere
\end{proof}

Each $d_v$ is linear in the dual variables, whereas
$\max_{v\in V}d_v$ is, in general, a convex piecewise-linear
function rather than an affine function of those variables. Along
the growth trajectory, however, Lemma~\ref{lem:cap-horizon} gives
$\max_{v\in V}d_v=t$, so the cap expression evolves affinely
with the accumulated growth time. Algorithm~\ref{algo1} therefore
uses $\max_{v\in V}d_v$ itself for both cap detection and the
remaining-cap calculation.

The values $d_v$ also determine the time at which an edge becomes
tight. If an edge $e=uv$ joins distinct current components $S_u$
and $S_v$, every previously grown laminar set containing $u$ lies
within $S_u$, and similarly for $v$. Hence the load on the
$e$-constraint is $d_u+d_v$. The earliest eligible edge-tight event occurs after
\begin{equation}\label{eq:bfpc-epsilon1}
\varepsilon_1=\min_{\substack{e=uv:\,S_u\ne S_v\\a_{S_u}+a_{S_v}>0}}
\frac{\beta c_e-d_u-d_v}{a_{S_u}+a_{S_v}}.
\end{equation}
The next vertex event occurs after
\begin{equation}\label{eq:bfpc-epsilon2}
\varepsilon_2=\min_{S\in\mathcal A}\gamma_{r(S)}.
\end{equation}
Let
\[
\varepsilon_3=\lambda\beta-\max_{v\in V}d_v
\]
be the remaining time to the component-cap. The next growth duration is
\begin{equation}\label{eq:bfpc-delta-event}
\Delta=\min\{\varepsilon_1,\varepsilon_2,\varepsilon_3\}.
\end{equation}
All active representatives grow simultaneously for this duration.
The events attaining the minimum are then processed at this same event
time. Operations within an event class are performed sequentially,
with no additional dual growth between them. If $\varepsilon_3=\Delta$,
the cap is reached and Growth stops immediately. Otherwise, if
$\varepsilon_1=\Delta$, eligible tight edges are processed one at a
time in the fixed edge order. After each edge is added, the current
components and edge eligibility are updated, and the edge-processing
loop continues as long as an eligible tight edge remains. Thus, an
edge that becomes eligible and tight because of a preceding merge is
processed in this same event-processing phase, not deferred to the
next positive-duration growth iteration.

If Growth has not terminated and $\varepsilon_2=\Delta$, the vertices
whose selected representatives have become tight are frozen one at a
time in the fixed vertex order. A current active component with zero
total residual potential is deactivated separately, one component per
outer iteration of Algorithm~\ref{algo1}. Such a deactivation is
checked before any new positive-duration growth. Hence, if several
components have zero residual potential at the same event time, they
are deactivated successively in the following outer iterations, with
no intervening dual growth. The outer stopping condition $Q>2$ is
checked automatically before each such iteration; no additional
component-count test is needed inside the deactivation step.

The $\varepsilon_2$ event is a vertex event: the selected representative
vertex becomes tight and is frozen. It does not necessarily deactivate
the current component. If the component remains unchanged, its
\emph{remaining deactivation horizon} is $\tau_D(S)=\gamma(S)$,
since its total residual potential decreases at unit rate as successive
representatives are frozen. Thus, the comparison of an edge event with
a set deactivation (E--D), or of the cap with a set deactivation
(D--C), uses $\tau_D(S)$, not the next single-vertex event time
$\varepsilon_2$. If $S$ is merged before deactivation, its horizon is
recomputed for the resulting current component. Empty minima in the
event-time expressions are interpreted as $+\infty$. A vertex event
that leaves positive component potential merely freezes that vertex;
a new representative is selected at the next growth iteration. The
activity indicator $a_S$ is distinct from the penalty $\lambda$.

\begin{algorithm}[H]
\caption{Truncated-Parameterized-Growth-Phase $(G,B,\lambda,\beta)$}\label{algo1}
\footnotesize
\textbf{Input:} $G=(V,E,c)$, $B,\lambda>0$, $\beta>0$, and fixed total orders on vertices and edges.\\
\textbf{Output:} Growth forest $F_{\mathrm g}$, $\mathcal L$, dual variables $y$, current components $\mathcal C$, activity flags $a$, and event history $\mathcal H$.
\begin{algorithmic}[1]
\State $F_{\mathrm g}\gets(V,\emptyset)$, $\mathcal C=\mathcal L\gets\{\{v\}:v\in V\}$, $\mathcal H\gets\emptyset$;
\State $\gamma_v\gets1$, $d_v\gets0$, $y_{v,\{v\}}\gets0$; initially $a_{\{v\}}=1$;
\While{$|\mathcal A|>2$}
    \State Choose $r(S)\in S$ with $\gamma_{r(S)}>0$ for each $S\in\mathcal A$ by the fixed vertex order;
    \State $\displaystyle\varepsilon_1\gets\min_{\substack{e=uv\in E,\ S_u\ne S_v,\ a_{S_u}+a_{S_v}>0}}\frac{\beta c_e-d_u-d_v}{a_{S_u}+a_{S_v}}$; \Comment{edge event}
    \State $\displaystyle\varepsilon_2\gets\min_{S\in\mathcal A}\gamma_{r(S)}$; \Comment{vertex event}
    \State $\varepsilon_3\gets\lambda\beta-\max_{v\in V}d_v$; \Comment{component-cap event}
    \State $\Delta\gets\min\{\varepsilon_1,\varepsilon_2,\varepsilon_3\}$;
    \State $\mathcal R^*\gets\{r(S):S\in\mathcal A,\ \gamma_{r(S)}=\varepsilon_2\}$;
    \State For each $S\in\mathcal A$, increase $y_{r(S),S}$ by $\Delta$ and decrease $\gamma_{r(S)}$ by $\Delta$;
    \State Increase $d_v$ by $\Delta$ for every vertex in an active component;
    \If{$\varepsilon_3=\Delta$}
      \State \textbf{break}; \Comment{the cap is terminal and has priority}
    \EndIf
    \If{$\varepsilon_1=\Delta$}
        \State Choose the first currently eligible tight edge $e^*=uv$ in the fixed edge order;
        \State Add $e^*$ to $F_{\mathrm g}$; merge its current components and update $\mathcal C,\mathcal L,a,\mathcal H$;
    \EndIf
    \If{$\varepsilon_2=\Delta$}
        \State Choose the first vertex $v$ in $\mathcal R^*$ in the fixed vertex order and freeze $v$;
        \State $\mathcal R^*\gets\mathcal R^*\setminus\{v\}$;
    \EndIf
   \If{there exists $S\in\mathcal C$ with $a_S=1$ and $\gamma(S)=0$}
    \State Choose such an $S$ whose least vertex is minimum;
    \State Deactivate $S$ and record its deactivation in $\mathcal H$; update $\mathcal A$ and $a$;
  \EndIf
\EndWhile
\State \Return $(F_{\mathrm g},\mathcal L,y,\mathcal C,a,\mathcal H)$.
\end{algorithmic}
\end{algorithm}

Algorithm~\ref{algo1} follows a single event-driven template: compute
$\varepsilon_1,\varepsilon_2,\varepsilon_3$, grow all active
representatives for $\Delta=\min\{\varepsilon_1,\varepsilon_2,\varepsilon_3\}$,
and then process the events at that time. The edge-processing while-loop
is a zero-time closure: it selects one currently eligible tight edge,
adds it, updates the current components, and checks again for newly
eligible tight edges. Such edges are therefore processed sequentially
at the same event time, not simultaneously as a batch and not deferred
to the next positive-duration growth iteration. The loop ends only
when no eligible tight edge remains or $Q=|\mathcal A|$ has fallen to
two.

If the cap is reached, Growth stops immediately and no structural event
is processed. Otherwise, when $\varepsilon_2=\Delta$, the vertex-
processing while-loop freezes the selected representatives that have
become tight, one at a time in the fixed vertex order. A component is
deactivated only when $\gamma(S)=0$; freezing one representative
does not by itself deactivate its component. The first IF-condition
inside the outer loop deactivates at most one zero-potential active
component per iteration. If several such components are due at the
same time, the remaining ones are handled in successive outer
iterations before any further positive-duration growth. Since the
outer while-condition is $Q>2$, the algorithm terminates automatically
as soon as a deactivation leaves only two active components. At a
merge, the new component is active if and only if at least one of its
two predecessor components was active. Every merge, freeze, and
deactivation is a zero-time operation.

A vertex event that leaves positive component potential merely freezes
the exhausted vertex, and a new representative is chosen at the next
growth iteration. If no intervening merge or cap occurs, the component's
total residual potential decreases at unit rate, so its remaining
deactivation horizon is $\tau_D(S)=\gamma(S)$. This is the horizon
used in the E--D and D--C analyses; it is not the single-vertex event
time $\varepsilon_2$. If $S$ is merged before deactivation, its horizon
is recomputed for the resulting current component. The activity
indicator $a_S$ is distinct from the penalty $\lambda$.

\begin{lemma}\label{lem:bfpc-growth-dual-feasible}
Let $(F_{\mathrm g},\mathcal L,y,\mathcal C,a,\mathcal H)$ be returned by
Algorithm~\ref{algo1}. Set
\[
\mu_v=\gamma_v\quad(v\in V),\qquad
\alpha=\lambda\beta-\max_{v\in V}d_v.
\]
Then $(y,\mu,\alpha,\beta)$ is feasible for \eqref{dual-1}.
\end{lemma}
\begin{proof}
All dual variables and residual potentials remain nonnegative,
because dual growth never exceeds the next vertex event.
By \eqref{eq:bfpc-residual},
$\sum_{S:v\in S}y_{v,S}+\mu_v=1$ for every $v$.
Every edge with endpoints in distinct current components has load
$d_u+d_v$. Edge events prevent an eligible edge from exceeding its
bound, while an edge between two inactive components receives no
further load. An edge already selected into $F_{\mathrm g}$ has both endpoints
in the same current component thereafter, so no later dual increase
crosses its cut. Thus all $e$-constraints remain feasible.
Finally, by Lemma~\ref{lem:cap-horizon}, the stopping horizon
$t\le\lambda\beta$ ensures
$\max_vd_v\le\lambda\beta$, so $\alpha\ge0$. By
Lemma~\ref{lem:bfpc-component-detection}, for every nonempty $T$,
\[
\sum_{S:T\subseteq S}Y_S+\alpha
\le \max_vd_v+\alpha=\lambda\beta.
\]
All constraints of \eqref{dual-1} are therefore satisfied.
\end{proof}

Each edge event decreases the number of current components, each
vertex can exhaust its potential only once, and each component can
be deactivated only once. Hence the growth phase processes $O(|V|)$
events. Together with the bound on $|\mathcal L|$ and the preceding
lemma, this yields a polynomial-time implementation.

\paragraph{Prune-Phase.}
We follow the iterative pruning rule of Paul et al.~\cite{PaulEtAl2020},
adapted to an unrooted forest. The relevant objects are the
\emph{historical inactive vertex sets}, not individual vertices.
Starting with the Growth forest, repeatedly choose an inactive
historical set whose currently retained vertices have at most one
incident edge to the remainder of the forest. Delete all its retained
vertices and their incident edges, and continue until no such set
exists. A set with no incident edge is an entire inactive component;
a set with exactly one incident edge is an inactive leaf set. This
also removes isolated inactive singleton components. No reverse edge
insertion order is used.

As isolated vertices incur component penalties in BFPC, we explicitly
maintain the retained vertex set $U$ in addition to the edge set.
For a forest $F=(U,E_F)$, the cut $\delta_F(X)$ contains the selected
edges with exactly one endpoint in $X\subseteq U$.

\begin{algorithm}[htbp]
\caption{Prune-Phase $(F_{\mathrm g},\mathcal L,\mathcal H)$}\label{algo2}
\textbf{Input:} Growth forest $F_{\mathrm g}$, historical laminar family
$\mathcal L$, and the event history $\mathcal H$ recording which sets
were deactivated.\\
\textbf{Output:} A pruned forest $F=(U,E_F)$.
\begin{algorithmic}[1]
\State $U\gets V$, $E_F\gets E(F_{\mathrm g})$;
\While{there exists a historical inactive set $S\in\mathcal L$ such that
       $S\cap U\ne\emptyset$ and $|\delta_{(U,E_F)}(S\cap U)|\le1$}
  \State Choose one such $S$ by a fixed order on $\mathcal L$;
  \State $U\gets U\setminus S$;
  \State $E_F\gets\{uv\in E_F:u,v\in U\}$;
\EndWhile
\State \Return $F=(U,E_F)$.
\end{algorithmic}
\end{algorithm}

Each iteration removes an entire retained portion of a historical
inactive set. If its boundary has one edge, deleting the set removes
an inactive leaf subtree without splitting the remaining forest; if
its boundary is empty, it removes a disconnected inactive component.
In both cases, $\mathrm{cost}(F)$ does not increase. The loop may
expose a new inactive leaf set, which is why the pruning test is
repeated. In particular, it is not a vertex-by-vertex deletion and
it is not a reverse-order traversal of the Growth edges. This is the
same degree-at-most-one pruning principle as in Paul et al., with no
protected root in the BFPC forest. Pruning by itself does not establish
the final budget feasibility or an approximation guarantee.

\paragraph{The main algorithm.}
Algorithm~\ref{algo3} combines growth on $F_{\mathrm g}$ with
iterative pruning to produce the parameterized forest $F_\beta$.
\begin{algorithm}[htbp]
\caption{Truncated-Parameterized-Primal-Dual
  ($\mathbf{TPPD}(G,B,\lambda,\beta)$)}\label{algo3}
\textbf{Input:} An edge-weighted graph $G=(V,E,c)$,
a budget $B$, a penalty $\lambda$, and a parameter $\beta>0$.\\
\textbf{Output:} A forest $F_\beta$ and the dual variables $y$.
\begin{algorithmic}[1]
\State $(F_{\mathrm g},\mathcal L,y,\mathcal C,a,\mathcal H)\gets$
  \textbf{Truncated-Parameterized-Growth-Phase}$(G,B,\lambda,\beta)$;
\State $F_\beta\gets$
  \textbf{Prune-Phase}$(F_{\mathrm g},\mathcal L,\mathcal H)$;
\State \Return $(F_\beta,y)$.
\end{algorithmic}
\end{algorithm}

\subsection{Budget Threshold and Pairwise Tight Events}\label{sec:threshold}
This subsection studies how the parameter $\beta$ affects the event
sequence and the serving cost of the forest returned by TPPD. The
high-level idea is to use the affine dependence of event times on
$\beta$ to describe the growth procedure piecewise: as long as the
combinatorial history is fixed, the dual variables, residual
potentials, and all relevant event horizons vary affinely with the
parameter. Changes in the event sequence can therefore occur only at
intersections of finitely many affine event-time functions. We use
this structure to establish a budget-crossing breakpoint in the
nondegenerate regime. We then compare executions on the two sides of
an isolated crossing by classifying the possible pairs of competing
events. These local comparisons motivate the subsequent search for a
critical historical component and the Forest-Pick construction.

We first handle the boundary parameter regimes and state the
budget-crossing result under its precise assumptions. We then prove
the affine event-time property by induction, which justifies the
breakpoint argument: the individual vertex, whole-component
deactivation, edge, and component-cap event times are treated
separately. Finally, we examine the five pairwise event types and
compare their limiting forests. The existence of a breakpoint does
not itself give a polynomial-time procedure for locating it, and a
local event comparison is not a complete global dual-fitting proof.

We now make the perturbation comparison precise. Let $\hat\beta$ be
a budget-crossing breakpoint and set
$\beta^- = \hat\beta-\varepsilon$ and
$\beta^+ = \hat\beta+\varepsilon$, where $\varepsilon>0$ is
sufficiently small. At an interior edge--deactivation tie, the
exact-tie convention processes the edge before the vertex event that
completes the deactivation. At an edge--cap or deactivation--cap tie,
the cap is terminal and stops Growth before the structural event is
processed. For the two perturbed parameters, the event with the
smaller actual time occurs first; hence an edge may precede the cap on
one side and the cap may precede the edge on the other. These exact-tie
conventions do not alter either perturbed run. Whenever the cap is
reached, Growth stops immediately; no later structural event is
processed.

\paragraph{Event terminology.}
An edge is called \emph{active--active} (\emph{AA}) if it joins two
distinct active current components, and \emph{active--inactive}
(\emph{AI}) if it joins an active and an inactive current component.
These labels refer to the component statuses immediately before the
edge event; an edge's type or eligibility may change after a merge or
deactivation. We retain the AA/AI distinction because the structural
and cost effects of a tight edge in the E--E, E--D, and E--C analyses
depend on whether it joins two active components or attaches an
inactive component to an active one.

We write \emph{E}, \emph{D}, and \emph{C} for an edge-tight event,
a component-deactivation event triggered when the total residual
potential of a current component reaches zero, and the component-cap
stopping boundary, respectively. The algorithm's $\varepsilon_2$
event is an individual vertex event; a D-event occurs only when the
last residual potential in a current active component is exhausted.
After the edge- and vertex-event processing at a given time, the next
outer iteration's deactivation test processes one zero-potential
component, if any, before further growth. We use \emph{EE}, \emph{ED},
and \emph{DD} for pairs of simultaneous structural events, whereas
\emph{EC} and \emph{DC} denote terminal edge--cap and
deactivation--cap competitions. The cap is a stopping boundary, not
a structural operation to be processed after another event.

\paragraph{Boundary regimes and zero-cost edges.}
The budget-crossing lemma is needed only in the nontrivial regime.
We first describe how the remaining cases are handled. Let
$G_0=(V,E_0)$, where $E_0=\{e\in E:c_e=0\}$, and let
$Z_1,\ldots,Z_q$ be the connected components of $G_0$. Once a forest
contains one vertex of a set $Z_i$, it can include all of $Z_i$ by
adding zero-cost edges, without changing its serving cost or number
of components. Thus an optimal solution may be assumed to contain
either all or none of each zero-cost component.

If $n\le2$, all feasible forests can be enumerated directly. If
$B<\lambda$, no nonempty forest is feasible, and the empty forest is
optimal. If $B=\lambda$, every nonempty feasible forest must have one
component and zero edge cost; a largest zero-cost component is
therefore optimal. If $\lambda<B<2\lambda$, every feasible nonempty
forest has exactly one component, so BFPC is precisely the unrooted
BMST problem with edge budget $B-\lambda$; we use the unrooted
2-approximation of Paul et al.~\cite{PaulEtAl2020,PaulEtAl2023Erratum}.

If $B=2\lambda$, a feasible forest has at most two components. A
forest with two components must have zero total edge cost, so it is
dominated in coverage by the union of the two largest zero-cost
components. A one-component feasible forest is a BMST solution with
edge budget $\lambda$. We therefore compare the unrooted BMST
2-approximation with edge budget $\lambda$ against the exact union of
up to two largest zero-cost components (using a spanning zero-cost tree in each), and return the better one.
This is a 2-approximation for the boundary case $B=2\lambda$: if the
optimal solution is connected, the BMST candidate covers at least
half its value; if it has two components, the zero-cost candidate
covers at least its value.

Finally, suppose $B>2\lambda$. If $q\le2$, the union of all zero-cost
components spans every vertex and has serving cost $q\lambda<B$, so
full coverage is optimal. The only remaining case is $q\ge3$. In
Algorithm~\ref{algo1}, every zero-cost edge is tight at time zero and
is processed by the edge-processing loop before positive-duration
growth. Once this zero-time closure is complete, the current
components are exactly $Z_1,\ldots,Z_q$, and every edge that can
subsequently be eligible joins distinct zero-cost components and has
strictly positive cost. In particular, this remaining regime
satisfies $n\ge3$, $B>2\lambda$, and the positive-edge assumption
needed below.

\begin{algorithm}[htbp]
\caption{Boundary-case handling for BFPC}\label{algo:bfpc-boundary}
\footnotesize
\textbf{Input:} $G=(V,E,c)$, $B>0$, and $\lambda>0$.\\
\textbf{Output:} A feasible BFPC forest; the boundary regimes are handled exactly or by a 2-approximation.
\begin{algorithmic}[1]
\State Compute the zero-cost connected components $Z_1,\ldots,Z_q$ of $G_0=(V,\{e:c_e=0\})$;
\If{$|V|\le2$}
  \State Enumerate all forests and return the best feasible one;
\ElsIf{$B<\lambda$}
  \State \Return the empty forest;
\ElsIf{$B=\lambda$}
  \State \Return a spanning tree of a largest zero-cost component;
\ElsIf{$\lambda<B<2\lambda$}
  \State \Return the unrooted BMST 2-approximation with edge budget $B-\lambda$;
\ElsIf{$B=2\lambda$}
  \State $T\gets$ the unrooted BMST 2-approximation with edge budget $\lambda$;
  \State $F_0\gets$ the union of spanning zero-cost trees of up to two largest zero-cost components;
  \State \Return the better of $T$ and $F_0$;
\Else
  \If{$q\le2$}
    \State \Return the union of spanning trees of all $Z_i$;
  \Else
    \State Apply the parameterized TPPD threshold and Forest-Pick construction of this section;
  \EndIf
\EndIf
\end{algorithmic}
\end{algorithm}

The last branch is the multi-component part studied in the remainder
of this section. The breakpoint lemma proves existence of a
suitable parameter in this branch; it does not, by itself, give a
polynomial-time threshold-localization procedure or establish the
BFPC approximation guarantee.

The proof of the following existence statement uses the affine
event-time lemma proved next.

\begin{lemma}[Budget-crossing breakpoint]\label{lem:budget-crossing}
Assume $n=|V|\ge3$, $B>2\lambda$, and that the zero-cost
subgraph has at least three connected components. After all zero-cost
edges have been processed at time zero, every edge that can be eligible
joins distinct zero-cost components and therefore has strictly positive
cost. Either a sufficiently small positive $\beta$ yields a
budget-feasible forest spanning all $n$ vertices, or there exists
$\hat\beta>0$ such that, for every sufficiently small
$\varepsilon>0$,
\begin{equation}\label{eq:threshold-budget}
 \mathrm{cost}(F_{\hat\beta-\varepsilon})>B
 \quad\text{and}\quad
 \mathrm{cost}(F_{\hat\beta+\varepsilon})\le B.
\end{equation}
Here $F_\beta$ is the forest returned by the fixed-order TPPD procedure.
\end{lemma}
\begin{proof}
If $0<\beta<1/\lambda$, the component-cap is reached before
elapsed growth time one. Since each vertex's residual potential
decreases at rate at most one, no vertex has exhausted its potential
and no component has been deactivated. Prune-Phase therefore retains
every vertex. If this full-coverage forest is feasible, it is optimal;
otherwise its serving cost is greater than $B$.

For the other endpoint, let $c_{\min}$ be the minimum cost of an
edge joining two distinct zero-cost connected components after the
zero-time closure; if no such edge exists, the edge condition below
is vacuous. Choose $\beta$ sufficiently large that
$\lambda\beta>n$ and, when $c_{\min}$ is defined,
$\beta c_{\min}>2n$. Up to elapsed time $n$, every $d_v$ is at
most $n$, so the load $d_u+d_v$ on any eligible edge is at most $2n$.
Consequently, no positive-cost intercomponent edge becomes tight
before the cap. The zero-cost components therefore remain separate.
Each such component $Z_i$ starts with total residual potential
$|Z_i|$ and, while active, its total residual potential decreases at
unit rate. Since $|Z_i|\le n<\lambda\beta$, the growth phase
reaches $Q=2$ and stops after deactivating all but two of these
components, before the cap. Prune-Phase removes the final inactive
components, including isolated ones, and retains the two remaining
zero-cost components. Their serving cost is exactly
$2\lambda<B$.

For a fixed combinatorial event history, the output edge and vertex
sets are fixed and hence their serving cost is constant.  By Lemma~\ref{lem:affine-events}, proved immediately below,
changes of history occur at roots of
pairwise affine event-time equalities.  There are finitely many
combinatorial histories and hence finitely many breakpoints on a
bounded parameter interval.  Going from the small-parameter
cost $>B$ to the large-parameter cost $<B$, at least one boundary
separates a left interval of cost $>B$ from a right interval of cost
$\le B$.  This is $\hat\beta$.
\end{proof}

\paragraph{Affine event times and a budget threshold.}
\begin{lemma}[Affine event times]\label{lem:affine-events}
Fix an open interval $I$ of values of $\beta$ on which the first
$j$ event-processing steps, the current components and their activity
statuses, and all representative choices are the same. Then, after
these steps, every dual variable $y_{v,S}$, every residual potential
$\gamma_v$, every load $d_v$, and the accumulated growth time are
affine functions of $\beta$ on $I$. Moreover, each individual
candidate time for an edge event, a vertex event, a component-
deactivation event, or the component-cap is affine on $I$. Hence,
$I$ can be partitioned at finitely many breakpoints into subintervals
on which the next event and its type are fixed.
\end{lemma}
\begin{proof}
We proceed by induction on the number of event-processing steps, using
the same event-by-event argument as Paul et al.~\cite{PaulEtAl2020}.
Before any positive-duration growth, all dual variables and loads are
zero, all residual vertex potentials equal one, and the accumulated
growth time is zero. Thus the assertion holds initially. The
zero-time processing of initially tight zero-cost edges does not
change any of these numerical quantities, so it also preserves the
base case.

Suppose that the assertion holds after the first $j$ steps, and
consider an open subinterval of $I$ on which the current components,
activity statuses, and representatives are fixed. For an eligible
edge $e=uv$ joining distinct current components $S_u$ and $S_v$, its
remaining time to tightness is
\[
 \tau_e(\beta)=
 \frac{\beta c_e-d_u(\beta)-d_v(\beta)}
      {a_{S_u}+a_{S_v}}.
\]
The denominator is fixed and belongs to $\{1,2\}$, so the induction
hypothesis implies that $\tau_e$ is affine in $\beta$. For each
active component $S$, the next individual vertex event has remaining
time $\gamma_{r(S)}(\beta)$; this is affine by the induction
hypothesis. More generally, the remaining time until the whole
component becomes inactive is
\[
 \tau_D(S)=\gamma(S)=\sum_{v\in S}\gamma_v(\beta),
\]
which is also affine because the current vertex set $S$ is fixed on
this interval. This formula accounts for the fact that the algorithm
freezes representatives one at a time: each such vertex event reduces
$\gamma(S)$, and, in the absence of an intervening merge or cap, the
component's total residual potential decreases at unit rate until it
reaches zero.

It remains to consider the component-cap. Let $t(\beta)$ be the
accumulated growth time at the current state. By the induction
hypothesis, $t$ is affine. Lemma~\ref{lem:cap-horizon} gives
$\max_{v\in V}d_v=t$ along the growth trajectory. Therefore the
remaining cap time is
\[
 \tau_C(\beta)=\lambda\beta-\max_{v\in V}d_v(\beta)
                =\lambda\beta-t(\beta),
\]
which is affine as well. Thus every individual candidate horizon---
including the vertex horizons, the whole-component deactivation
horizons, and the cap horizon---is affine on the fixed-history
interval.

The algorithmic next positive-duration growth is the minimum of the
finite family of affine edge, representative-vertex, and cap
horizons. The component-deactivation horizons $\tau_D(S)$ are affine
as well, but they are not an additional fourth term in $\Delta$:
a component reaches zero total potential through its successive
single-vertex events. These affine functions and horizons have only
finitely many pairwise intersections, which partition $I$ into
subintervals on each of which the next algorithmic event is fixed;
fixed tie orders resolve identical or isolated ties. On one such
subinterval, the growth increment $\Delta(\beta)$ is affine. For every active component $S$, the algorithm adds
$\Delta(\beta)$ to its selected dual variable $y_{r(S),S}$ and
subtracts the same quantity from $\gamma_{r(S)}$; it also adds
$\Delta(\beta)$ to $d_v$ for each vertex in an active component and
to the accumulated time $t$. Hence all these quantities remain
affine after the growth step. Edge insertions, vertex freezing, and
component deactivations are zero-time operations: they change the
combinatorial state but do not change the numerical values. Once the
new state and representatives are fixed on a subinterval, the
induction hypothesis applies to the next step. This completes the
induction.
\end{proof}

For clarity, exact ties are resolved by a fixed perturbation-based
priority: the cap is terminal and is processed first; before the cap,
eligible tight edges precede vertex events. Within
the edge and vertex classes, the fixed total orders on edges and
vertices are used, respectively; zero-potential components are
deactivated in the order of their least vertices. After each zero-time
edge merge, edge eligibility and the value of $Q$ are rechecked. These conventions
select a unique execution at an exact tie and do not create a new
parameter breakpoint. Different affine functions may intersect at
an isolated breakpoint, including a terminal edge--cap intersection.

\paragraph{The two limiting growth runs.}
Put $\beta^\pm=\hat\beta\pm\varepsilon$,
$F^\pm=F_{\beta^\pm}$, and let $y^\pm$ be the corresponding
dual variables. The breakpoint is oriented so that
$\mathrm{cost}(F^-)>B\ge\mathrm{cost}(F^+)$. Since growth stops
at $Q=2$ or the cap, no later tied event is processed.

\begin{lemma}[Perturbed growth runs]\label{lem:short-sync}
Let $\beta^\pm=\hat\beta\pm\varepsilon$ approach an isolated
pairwise event crossing. Suppose the runs have the same limiting
history before the crossing and no independent tie occurs along the
subsequent limiting continuation. Then, for every $v\in S\subseteq V$,
\[
  |y^+_{v,S}-y^-_{v,S}|=O(\varepsilon).
\]
In particular, the two runs have the same limiting dual vector,
although their output forests may differ.
\end{lemma}
\begin{proof}
By Lemma~\ref{lem:affine-events}, competing event times differ by
$O(\varepsilon)$. Each dual coordinate increases at rate at most one;
thus any discrepancy lasting $O(\varepsilon)$ contributes only
$O(\varepsilon)$. We consider the possible crossings.

\emph{E--E.} If both edges are processed, the edge closure yields
the same component unions, regardless of their order. If the first
edge reduces $Q$ to two, both runs stop within $O(\varepsilon)$;
the newly formed, possibly different components receive no further
dual growth.

\emph{E--D.} Let $X$ be about to deactivate. If the edge is
independent of $X$, the operations commute. If it joins $X$ to a
component with positive limiting potential, both orders produce the
same active union within $O(\varepsilon)$ growth. The remaining case
joins $X$ to an inactive component $Y$: the edge-first run may merge
$X$ and $Y$, whereas the deactivation-first run leaves them separate.
In the latter run, the edge slack
$s_e=\beta c_e-d_u-d_v$ is $O(\varepsilon)$ and stays unchanged while
both parts are inactive. If an active component later reaches either
part, the edge becomes eligible and its slack decreases at rate at
least one; within $O(\varepsilon)$ further growth it is processed or
becomes internal, unless the contacting component deactivates or the
run stops first. In the former case it remains a pending inactive-only
connection. Each such contact causes only $O(\varepsilon)$
differential growth.

\emph{D--D.} Both deactivations occur within $O(\varepsilon)$,
unless the first makes $Q=2$, in which case both runs stop in that
interval.

\emph{E--C and D--C.} One run stops at the cap; the other processes
the edge or deactivation first and then stops at $Q=2$ or reaches the
cap after at most $O(\varepsilon)$ additional growth.

An individual vertex event that does not deactivate its component
merely switches representatives, with at most $O(\varepsilon)$
differential growth. Thus, after each crossing, the active growth
states agree again up to the inactive-only discrepancy above, or
both runs have stopped. A pending near-tight edge is resolved in $O(\varepsilon)$
growth whenever it meets an active component with positive limiting
potential; otherwise that contact lasts only $O(\varepsilon)$.
There are finitely many edge merges, vertex events, and deactivations.
Induction over this finite event history gives the asserted bound
for every dual coordinate.
\end{proof}

The lemma compares dual limits at an isolated pairwise crossing; it
does not assert that the two limiting forests coincide or cover
multiple independent simultaneous crossings.

\subsection{Critical Historical Components and Forest-Pick}\label{sec:historical-pick}
The goal of this subsection is to convert a budget-crossing pair of
TPPD forests into a feasible candidate while preserving the Growth
history needed for the later coverage analysis. We begin with the
feasible limiting forest and examine the recorded historical
components along the part where the two executions differ. If the
feasible forest can already be returned, no further construction is
needed. Otherwise, we identify the first historical attachment that
would violate the budget, determine its critical set $S_t$, and invoke
\textsc{Pick} to obtain a feasible forest $F_{\mathrm{out}}$ together
with an over-budget auxiliary forest $\widehat F$. The cases below
explain how the initial feasible forest and the attachment order are
chosen for EC, ED, DC, EE, and DD; connector exchanges are tested
separately. We then formalize the recursive search and the picking
procedures. This construction supplies candidates and witnesses but
does not by itself prove a global approximation ratio.

Under $\mathrm{cost}(F^-)>B\ge\mathrm{cost}(F^+)$, we restore
Growth-history pieces from a feasible base forest until the first strict
budget crossing
\begin{equation}\label{eq:critical-casewise}
 \mathrm{cost}(F_{t-1})\le B<\mathrm{cost}(F_t).
\end{equation}
The newly entered historical component is $S_t\in\mathcal L$. For the candidates used
in the dual coverage argument, the Growth history must certify a
previously deactivated component $D\in\mathcal L$ with $S_t\subseteq D$.
Thus Lemma~\ref{lem:inactive-mu} applies to the entire critical set,
not just to its last selected vertex. Write $F_0$ for the feasible forest just
before entering $S_t$, and $e=(u,w)$ for its entering edge, with
$w\in S_t$. Connector exchanges and changes in component count are
tested separately. The EC, ED/DC, EE, and DD configurations are illustrated
beside their corresponding case discussions below.

\paragraph{EC: two orientations (EC-I and EC-II).}
Write $F_E$ and $F_C$ for the edge-first-side and cap-first-side limiting forests. If $\mathrm{cost}(F_E)\le B<\mathrm{cost}(F_C)$ (EC-I), return $F_E$ directly; the coverage analysis of this branch is left to Appendix~\ref{app:direct-edge-pick}. If $\mathrm{cost}(F_C)\le B<\mathrm{cost}(F_E)$ (EC-II), start with the \emph{whole} feasible forest $F^+=F_C=T_A\cup T_B\cup T_C\cup T_D$, rather than starting with $T_A$ alone. Retain all four trees while exposing the recorded historical pieces $S_1,S_2,\ldots$ that lie in previously deactivated components; stop at the first strict budget crossing~\eqref{eq:critical-casewise}. The new part at that step is $S_t\subseteq D$ for some deactivated $D$, to which Algorithm~\ref{algo:pick-bfpc} is applied. In particular, $T_B$ already belongs to $F^+$ and is not a newly introduced historical piece. By Lemma~\ref{lem:edge-cost-reduction} and~\eqref{eq:join-cost}, connecting two retained trees through a single edge $e$ cannot increase their serving cost. Such an attachment to $T_B$ cannot cause the first strict budget crossing, so $S_t\ne T_B$. This conclusion concerns the attachment edge, not the aggregate cost of an unrevealed path: any intermediate historical pieces are introduced and tested separately. No tree of $F^+$ is discarded, and Lemma~\ref{lem:inactive-mu} gives $\mu_v=0$ for every $v\in S_t$.

\tikzset{
  bfpcWhite/.style={circle,draw=black,line width=.7pt,fill=white,minimum size=8mm,inner sep=.5pt},
  bfpcStripe/.style={circle,draw=black,line width=.7pt,pattern=north east lines,pattern color=black!85,minimum size=7mm,inner sep=.4pt},
  bfpcBoldStripe/.style={circle,draw=black,line width=1pt,pattern=north east lines,pattern color=black!85,minimum size=7.5mm,inner sep=.5pt},
  bfpcLine/.style={line width=.85pt},
  bfpcDash/.style={line width=.8pt,dash pattern=on 3.5pt off 2.2pt}}

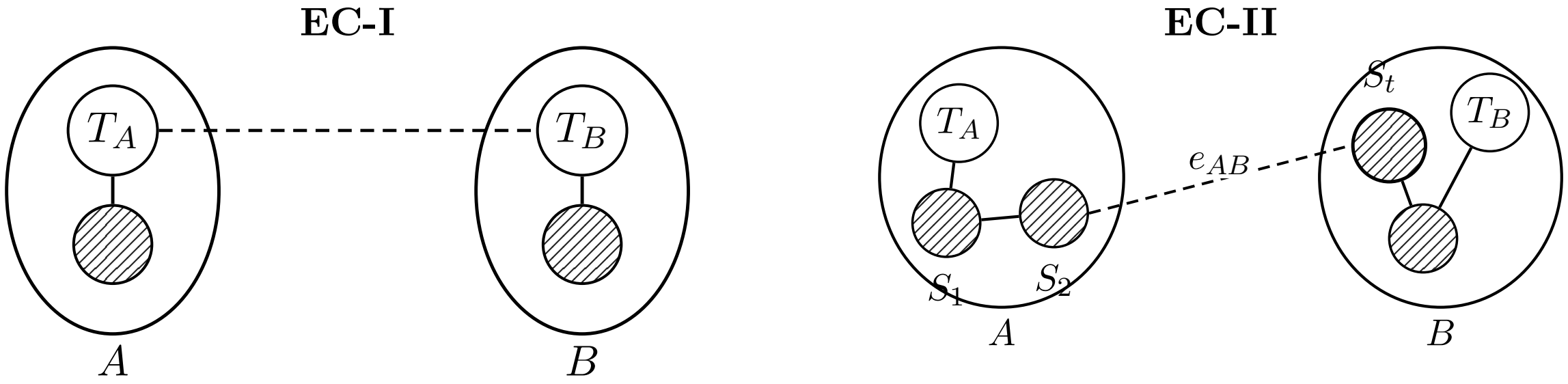
\begin{figure}[H]
\centering\small
\begin{minipage}[t]{.48\linewidth}\centering
\textbf{EC-I}\par\vspace{2pt}
\resizebox{.85\linewidth}{!}{\begin{tikzpicture}[font=\small]
 \draw[bfpcLine](1.3,1.8) ellipse (.95 and 1.28);
 \draw[bfpcLine](5.5,1.8) ellipse (.95 and 1.28);
 \node[bfpcWhite](ta) at (1.3,2.34) {$T_A$};\node[bfpcStripe](s1) at (1.3,1.32) {};
 \node[bfpcWhite](tb) at (5.5,2.34) {$T_B$};\node[bfpcStripe](s2) at (5.5,1.32) {};
 \draw[bfpcLine](ta)--(s1);\draw[bfpcLine](tb)--(s2);
 \draw[bfpcDash](ta.east)--(tb.west);
 \node at (1.3,.28) {$A$}; \node at (5.5,.28) {$B$};
\end{tikzpicture}}
\end{minipage}\hfill
\begin{minipage}[t]{.48\linewidth}\centering
\textbf{EC-II}\par\vspace{2pt}
\resizebox{.85\linewidth}{!}{\begin{tikzpicture}[font=\small]
 \draw[bfpcLine](1.48,1.8) ellipse (1.26 and 1.34);
 \node[bfpcWhite](ta) at (1.04,2.36) {$T_A$};
 \node[bfpcStripe](s1) at (.91,1.33) {};
 \node[bfpcStripe](s2) at (2.02,1.43) {};
 \draw[bfpcLine](ta)--(s1);\draw[bfpcLine](s1)--(s2);
 \node[below=1pt] at (s1.south) {$S_1$};\node[below=1pt] at (s2.south) {$S_2$};
 \draw[bfpcLine](6.01,1.8) ellipse (1.25 and 1.34);
 \node[bfpcBoldStripe](st) at (5.48,2.13) {};
 \node[bfpcStripe](sb) at (5.83,1.17) {};
 \node[bfpcWhite](tb) at (6.52,2.47) {$T_B$};
 \draw[bfpcLine](st)--(sb);\draw[bfpcLine](sb)--(tb);
 \draw[bfpcDash](s2.east)--node[above,fill=white,inner sep=1pt]{$e_{AB}$}(st.west);
 \node at (5.38,2.84) {$S_t$};
 \node at (1.48,.20) {$A$};\node at (6.01,.20) {$B$};
\end{tikzpicture}}
\end{minipage}
\caption{The two EC configurations. In EC-II the dashed $e_{AB}$ connects $S_2$ and $S_t$, not $T_B$; the scan starts from the complete feasible $F^+$.}
\label{fig:pick-cases-2-3}
\end{figure}

\begin{figure}[H]
\centering\small
\begin{minipage}[t]{.48\linewidth}\centering
\textbf{ED}\par\vspace{2pt}
\resizebox{.90\linewidth}{!}{\begin{tikzpicture}[font=\small]
 \draw[bfpcLine](3.10,.42) ellipse (2.85 and .78);
 \node[bfpcWhite](ta) at (.79,.42) {$T_A$};
 \node[bfpcStripe](s1) at (2.13,.42) {};
 \node[bfpcStripe](s2) at (3.29,.42) {};
 \node[bfpcBoldStripe](st) at (4.51,.42) {};
 \draw[bfpcLine](ta)--(s1);\draw[bfpcLine](s1)--(s2);\draw[bfpcLine](s2)--(st);
 \node[above=1pt] at (s1.north) {$S_1$};
 \node[above=1pt] at (s2.north) {$S_2$};
 \node[above=1pt] at (st.north) {$S_t$};
 \draw[bfpcDash](st.east)--(6.05,.42);
 \draw[bfpcDash](6.39,.42) circle (.33);
 \node at (3.08,-.53) {$A$};\node at (6.39,-.16) {$B$};
\end{tikzpicture}}
\end{minipage}\hfill
\begin{minipage}[t]{.48\linewidth}\centering
\textbf{DC}\par\vspace{2pt}
\resizebox{.90\linewidth}{!}{\begin{tikzpicture}[font=\small]
 \foreach \x/\lbl in {1.10/A,3.10/B,5.10/C}{
    \draw[bfpcLine](\x,2.30) ellipse (.49 and .53);\node at (\x,1.62) {$\lbl$};}
 \draw[bfpcDash](3.12,.25) ellipse (2.86 and 1.10); 
 \draw[bfpcLine](1.80,.25) ellipse (1.05 and .82);
 \draw[bfpcLine](4.40,.25) ellipse (1.05 and .82);
 \node[bfpcWhite](l1) at (1.80,.65) {};
 \node[bfpcWhite](l2) at (1.80,-.19) {};
 \node[bfpcBoldStripe](r1) at (4.40,.65) {};
 \node[bfpcWhite](r2) at (4.40,-.19) {};
 \draw[bfpcLine](l1)--(l2);\draw[bfpcLine](r1)--(r2);
 \draw[bfpcLine](l1.east)--(r1.west);
 \node[right=2pt] at (r1.east) {$S_t$};
 \node at (1.80,-.76) {$X_1$};\node at (4.40,-.76) {$X_2$};
 \node at (6.19,-.34) {$D$};
\end{tikzpicture}}
\end{minipage}
\caption{The ED and DC searches for a critical historical component. The initial ED overview row has been omitted; the enclosing historical set $D$ in DC is dashed.}
\label{fig:pick-cases-ed-dc}
\end{figure}
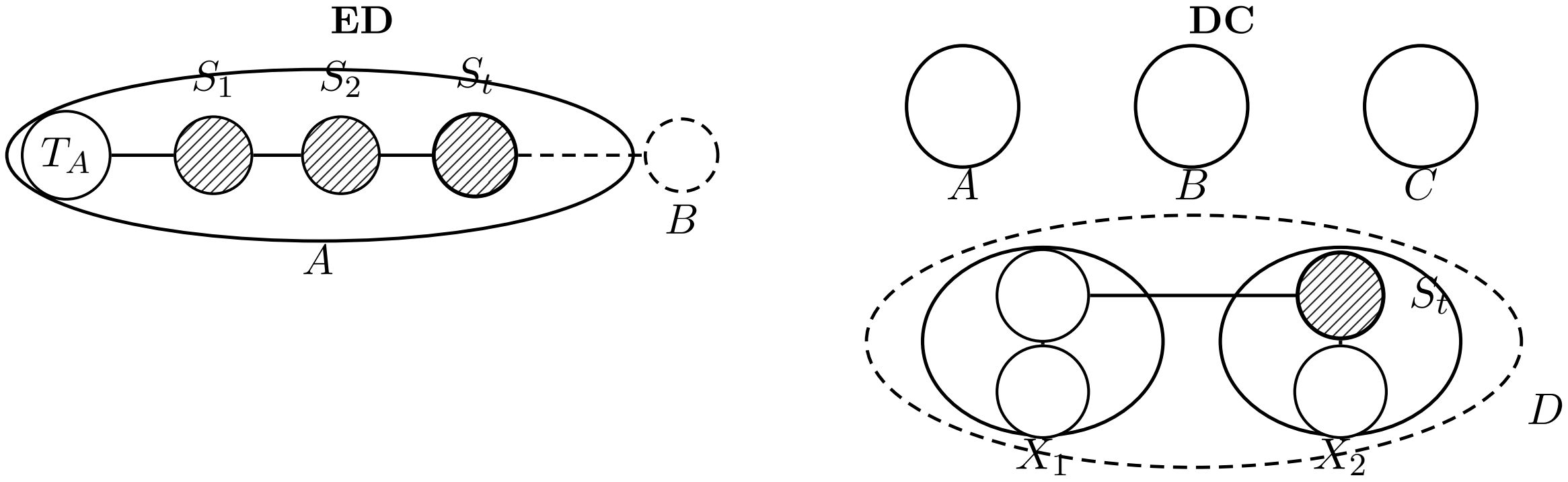

\paragraph{ED: edge--deactivation.}
For the AA--deactivation configuration, begin with the feasible $T_A\cup T_C$ and expand the $T_A$ tree toward $T_B$ along the recorded growth path, including its historically inactive parts. The first expansion beyond $B$ identifies $S_t$ (Fig.~\ref{fig:pick-cases-ed-dc}). If the edge is disjoint from the expiring component, first choose the corresponding feasible rooted base; the same scan applies.

\paragraph{DC: deactivation--cap.}
Let $D$ be the component deactivated on the feasible side, while the cap-side forest is over budget. Search inside $D$ using Algorithm~\ref{algo:find-critical}. If the feasible forest cannot afford an additional singleton component, replace one retained tree by a singleton of $D$ before starting, thereby keeping the number of components unchanged. Retain the original feasible forest as a candidate. Only a verified over-budget extension is passed to Algorithm~\ref{algo:pick-bfpc}; see Fig.~\ref{fig:pick-cases-ed-dc}.

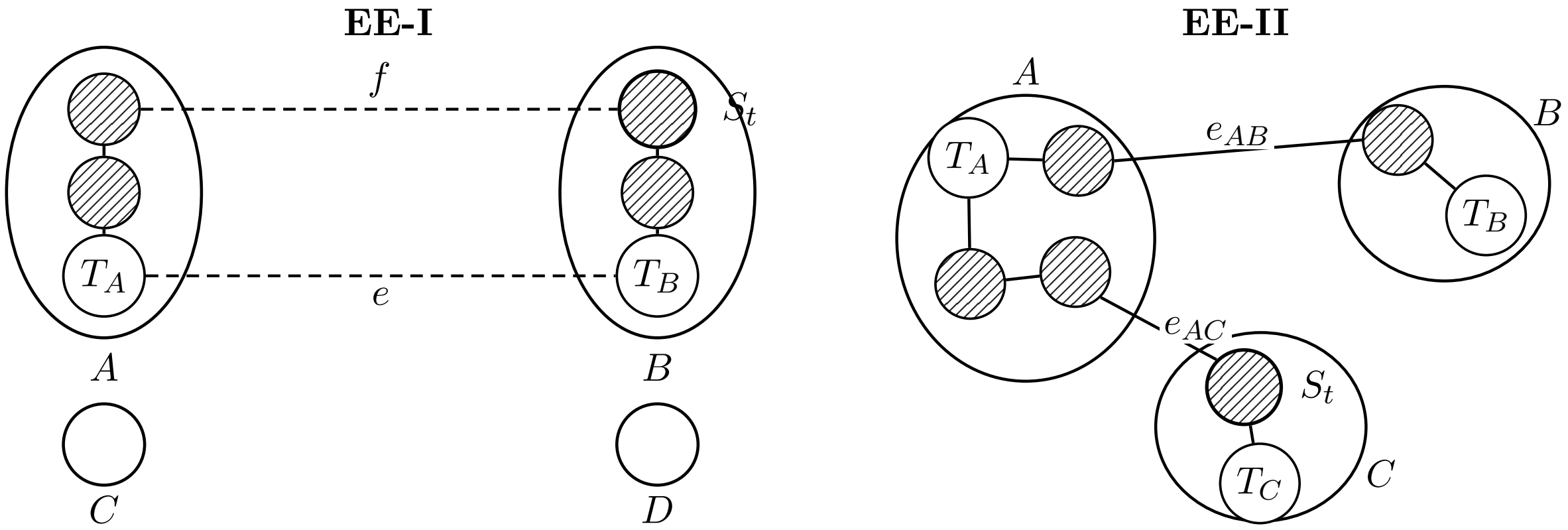
\begin{figure}[H]
\centering\small
\begin{minipage}[t]{.48\linewidth}\centering
\textbf{EE-I}\par\vspace{2pt}
\resizebox{.98\linewidth}{!}{%
\begin{tikzpicture}[font=\small]
 \draw[bfpcLine] (0,0) ellipse (.96 and 1.43);
 \draw[bfpcLine] (5.45,0) ellipse (.96 and 1.43);
 \node[bfpcStripe] (aTop) at (0,.82) {};
 \node[bfpcStripe] (aMid) at (0,0) {};
 \node[bfpcWhite] (ta) at (0,-.82) {$T_A$};
 \node[bfpcBoldStripe] (st) at (5.45,.82) {};
 \node[bfpcStripe] (bMid) at (5.45,0) {};
 \node[bfpcWhite] (tb) at (5.45,-.82) {$T_B$};
 \draw[bfpcLine] (aTop.south)--(aMid.north);
 \draw[bfpcLine] (aMid.south)--(ta.north);
 \draw[bfpcLine] (st.south)--(bMid.north);
 \draw[bfpcLine] (bMid.south)--(tb.north);
 \draw[bfpcDash] (aTop.east)--node[above=2pt,fill=white,inner sep=1pt]{$f$}(st.west);
 \draw[bfpcDash] (ta.east)--node[below=2pt,fill=white,inner sep=1pt]{$e$}(tb.west);
 \node[right=3pt] at (st.east) {$S_t$};
 \node at (0,-1.72) {$A$};
 \node at (5.45,-1.72) {$B$};
 \draw[bfpcLine] (0,-2.48) circle (.40);
 \draw[bfpcLine] (5.45,-2.48) circle (.40);
 \node at (0,-3.12) {$C$};
 \node at (5.45,-3.12) {$D$};
\end{tikzpicture}%
}
\end{minipage}\hfill
\begin{minipage}[t]{.48\linewidth}\centering
\textbf{EE-II}\par\vspace{2pt}
\resizebox{.87\linewidth}{!}{\begin{tikzpicture}[font=\small]
 \draw[bfpcLine](1.40,2.25) ellipse (1.30 and 1.44);
 \node[bfpcWhite](ta) at (.82,3.06) {$T_A$};
 \node[bfpcStripe](au) at (1.93,3.03) {};
 \node[bfpcStripe](al) at (.84,1.79) {};
 \node[bfpcStripe](ar) at (1.90,1.91) {};
 \draw[bfpcLine](ta)--(au);\draw[bfpcLine](ta)--(al);\draw[bfpcLine](al)--(ar);
 \node at (1.40,3.93) {$A$};
 \draw[bfpcLine](5.62,2.80) ellipse (1.06 and .98);
 \node[bfpcStripe](bu) at (5.15,3.24) {};
 \node[bfpcWhite](tb) at (6.04,2.48) {$T_B$};
 \draw[bfpcLine](bu)--(tb);\node at (6.66,3.52) {$B$};
 \draw[bfpcLine](3.77,.35) ellipse (1.06 and .95);
 \node[bfpcBoldStripe](st) at (3.60,.75) {};
 \node[bfpcWhite](tc) at (3.76,-.22) {$T_C$};\draw[bfpcLine](st)--(tc);
 \node[right=1pt] at (st.east) {$S_t$};\node at (4.98,-.12) {$C$};
 \draw[bfpcLine](au.east)--node[above,fill=white,inner sep=1pt]{$e_{AB}$}(bu.west);
 \draw[bfpcLine](ar.south east)--node[right,fill=white,inner sep=1pt]{$e_{AC}$}(st.north west);
\end{tikzpicture}}
\end{minipage}
\caption{The two EE subcases. The disks around $T_A$ and the shaded pieces in EE-I are smaller to show both competing edges clearly; $S_t$ is marked on a shaded component. EE-II starts from the full feasible $F^+$.}
\label{fig:pick-cases-4-5}
\end{figure}

\paragraph{EE: two subcases (EE-I and EE-II).}
Let $F_{AB}$ be the feasible limiting forest with connected part $R_{AB}=T_A\cup H_{AB}\cup T_B$. In EE-I, two edges compete between the same active parts. Starting at $R_{AB}$, expose the hatched historically inactive parts on the $T_A$ side, and then those on the $T_B$ side. The first over-budget attachment, if any, gives $S_t$. In EE-II, the competing edges are $e_{AB}$ and $e_{AC}$. Here, too, start the historical expansion from the \emph{whole} feasible limiting forest $F^+$, keeping every tree already retained by iterative pruning, instead of expanding an isolated $T_A$. Expose the pieces $S_1,S_2,\ldots$ inside previously deactivated historical sets in the recorded order, and retain the deactivated ancestor of each candidate $S_t$. By~\eqref{eq:join-cost}, a single edge joining two retained trees is not itself a strict budget-crossing attachment. If the candidate $e_{AC}$ replaces an already selected $e_{AB}$, \emph{remove $e_{AB}$ immediately}, and re-evaluate the resulting forest before testing the budget. For a pure exchange that preserves the component count,
\[
 \mathrm{cost}\bigl((F+e_{AC})-e_{AB}\bigr)-\mathrm{cost}(F)
   =c(e_{AC})-c(e_{AB}).
\]
Apply \textsc{Prune-Phase} and test the budget after the exchange, always using the retained trees of $F^+$ as the initial base. Continue the rooted scan to locate $S_t$; if the exchange itself crosses the budget, record it separately rather than assigning it to a nonexistent historical set. When the first AA edge already makes $Q=2$, the other tight edge is never selected in that run (Fig.~\ref{fig:pick-cases-4-5}).

\paragraph{DD: deactivation--deactivation.}
Suppose $F_{AB}=T_A\cup T_B$ is feasible but
$F_{AC}=T_A\cup T_C$ is over budget. Discard $T_B$, retain
$R=T_A$, and invoke \textsc{FindCritical} on the historical
inactive component $C$. The active-child recursion described below
identifies $S_t$.

\begin{figure}[H]
\centering\small
\resizebox{.36\linewidth}{!}{%
\begin{tikzpicture}[font=\small]
 \node[draw=black,circle,line width=.8pt,minimum size=16mm,inner sep=1pt] (A) at (0,0) {$A$};
 \node[draw=black,dashed,circle,line width=.8pt,minimum size=16mm,inner sep=1pt] (B) at (2.15,0) {$B$};
 \node[draw=black,dashed,circle,line width=.8pt,minimum size=16mm,inner sep=1pt] (C) at (4.30,0) {$C$};
\end{tikzpicture}%
}
\caption{DD: three distinct components $A,B,C$; the inactive components $B$ and $C$ have dashed boundaries and no edge joins them.}
\label{fig:pick-case-dd}
\end{figure}
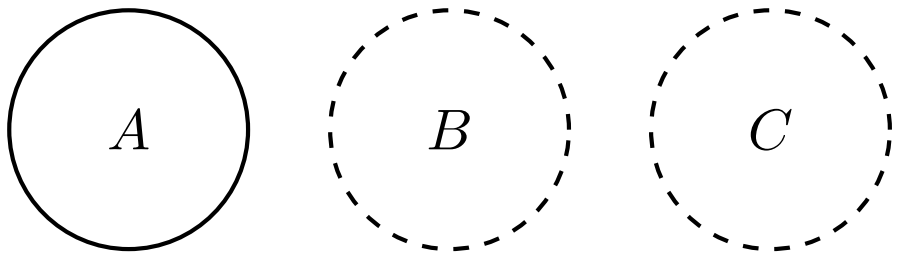

\paragraph{Recursive search inside a deactivated component.}
The same routine is used for the DC and DD configurations.  Let $D\in\mathcal L$ be the historical component to be searched and let $R$ be a forest disjoint from $D$.  Write $T_U^G$ for the tree induced by the recorded Growth edges on a historical component $U$.  We call \textsc{FindCritical} when
\begin{equation}\label{eq:find-critical-precond}
 \mathrm{cost}(R\cup\{w\})\le B\quad(w\in D),\qquad \mathrm{cost}(R\cup T_D^G)>B.
\end{equation}
For DD, $R=T_A$ and the first inequality follows from $\mathrm{cost}(T_A\cup T_B)\le B$.  For DC, $R$ is obtained by retaining a feasible collection of components, possibly after discarding a retained tree; we check both inequalities before calling the routine.

\begin{algorithm}[htbp]
\caption{\textsc{FindCritical}$(D,R)$: recursive search inside a historical inactive set}\label{algo:find-critical}
\footnotesize
\textbf{Input:} $D\in\mathcal L$ and a disjoint forest $R$ satisfying~\eqref{eq:find-critical-precond}.\\
\textbf{Output:} $(F_0,S_t,g,w)$, where $F_0$ is feasible, $S_t\in\mathcal L$ is a historical component, and $g=(u,w)$ enters $S_t$ from $F_0$.
\begin{algorithmic}[1]
\Procedure{FindCritical}{$D,R$}
  \State Let $D=D_1\mathbin{\dot\cup}D_2$ be the last Growth merger of $D$;
  \State choose $D_1$ active immediately before that merger;
         \Comment{break ties deterministically}
  \State orient the merger edge $g=(u,w)$ with $u\in D_1$, $w\in D_2$;
  \If{$\mathrm{cost}(R\cup T_{D_1}^G)>B$}
     \State \Return \Call{FindCritical}{$D_1,R$};
         \Comment{recurse into the over-budget active child}
  \Else
     \State $F_0\gets R\cup T_{D_1}^G$, $S_t\gets D_2$;
     \State \Return $(F_0,S_t,g,w)$;
  \EndIf
\EndProcedure
\end{algorithmic}
\end{algorithm}

\begin{lemma}[Correctness of the recursive critical-set search]\label{lem:find-critical-correct}
Under~\eqref{eq:find-critical-precond}, Algorithm~\ref{algo:find-critical}
terminates after at most $|D|-1$ recursive calls and returns a historical
set $S_t$ and a merger edge $g=(u,w)$ such that
\[
 \mathrm{cost}(F_0)\le B<\mathrm{cost}\bigl(F_0\cup\{g\}\cup T_{S_t}^G\bigr),
 \qquad u\in V(F_0),\quad w\in S_t.
\]
The set $S_t$ lies inside a previously deactivated component $D$. Accordingly, $\mu_v=0$ for every $v\in S_t$ by Lemma~\ref{lem:inactive-mu}.
\end{lemma}
\begin{proof}
Each recursion replaces $D$ by a strict historical child $D_1$ and
preserves $\mathrm{cost}(R\cup T_{D_1}^G)>B$ and the singleton feasibility
condition.  Since $T_{\{z\}}^G$ has no edges,
$\mathrm{cost}(R\cup T_{\{z\}}^G)=\mathrm{cost}(R\cup\{z\})\le B$, so recursion cannot reach a
singleton.  At a terminating merger,
$\mathrm{cost}(R\cup T_{D_1}^G)\le B$ but
\[
 \mathrm{cost}(R\cup T_D^G)=
 \mathrm{cost}\bigl((R\cup T_{D_1}^G)\cup\{g\}\cup T_{D_2}^G\bigr)>B.
\]
Thus $F_0=R\cup T_{D_1}^G$, $S_t=D_2$, and $g$ satisfy the claim.
The entering edge has exactly one endpoint outside $V(F_0)$.
\end{proof}

\paragraph{Picking within a critical historical component.}
Following Paul et al.~\cite{PaulEtAl2020}, \textsc{Pick} recursively
explores the Growth merger tree within $S_t$. It extends one retained
tree at a time; the first unaffordable connecting edge determines
$(\widehat F,\hat v)$, while $\widehat F-\hat v$ is feasible.

\begin{algorithm}[htbp]
\caption{\textsc{Pick}$(S,w,F)$: BFPC adaptation of Paul's routine}\label{algo:pick-bfpc}
\footnotesize
\textbf{Input:} A Growth-history component $S$ ($|S|\ge2$), a feasible forest
$F$ with $V(F)\cap S=\{w\}$, $w\in S$, and
$\mathrm{cost}(F)\le B<\mathrm{cost}(F\cup T_S^G)$.\\
\textbf{Output:} $(F_{\mathrm{pick}},\widehat F,\hat v)$, where the first
forest is feasible and the second is over budget.
\begin{algorithmic}[1]
\Procedure{Pick}{$S,w,F$}
  \State Let $S=S_1\mathbin{\dot\cup}S_2$ be the last Growth merger,
         oriented so $w\in S_1$;
  \State let $g=(u,v)$ be that merger edge, $u\in S_1$, $v\in S_2$;
  \State $F_1\gets F\cup T_{S_1}^G$;
  \If{$\mathrm{cost}(F_1)>B$}
     \State \Return \Call{Pick}{$S_1,w,F$};
  \ElsIf{$\mathrm{cost}(F_1\cup\{g\})>B$}
     \State $\widehat F\gets F_1\cup\{g\}$; $\hat v\gets v$;
     \State \Return $(\widehat F-\hat v,\widehat F,\hat v)$;
  \Else
     \State \Return \Call{Pick}{$S_2,v,F_1\cup\{g\}$};
     \Comment{equality with $B$ is still feasible}
  \EndIf
\EndProcedure
\end{algorithmic}
\end{algorithm}

The entering edge is handled by \textsc{Enter--Pick} below;
a pure connector exchange is not passed to \textsc{Pick}.

\begin{lemma}[Zero residual potential in a deactivated component]\label{lem:inactive-mu}
Suppose a historical component $D\in\mathcal L$ is marked inactive at a deactivation event during Growth. Then at the end of this growth run,
\[
 \mu_v=\gamma_v=1-\sum_{S:v\in S}y_{v,S}=0
 \qquad (v\in D).
\]
Consequently, for any historical set $S_t\subseteq D$, every $v\in S_t$ has $\mu_v=0$; in particular, the vertex $\hat v$ removed by \textsc{Pick} has $\mu_{\hat v}=0$ if $\hat v\in S_t$.
\end{lemma}
\begin{proof}
At the deactivation of $D$, the growth rule requires $\gamma(D)=\sum_{v\in D}\gamma_v=0$. Each summand is nonnegative, so every $\gamma_v$ with $v\in D$ is zero. Residual vertex potentials can only decrease during subsequent dual growth and cannot become negative, hence they remain zero. The stated identity follows from the definition of $\gamma_v$ and $\mu_v$.
\end{proof}
The same conclusion holds for a common limiting dual solution from two perturbed runs whenever the zero-potential property holds in one run and the dual variables converge to the same limit.

\begin{lemma}\label{lem:pick-witness}
Suppose a feasible base forest is extended through a single entering edge into a vertex-disjoint historical component, with a strictly over-budget full extension.  Then the picking procedure returns a forest $\widehat F$ and a leaf $\hat v$ of $\widehat F$ such that
\[
 \mathrm{cost}(\widehat F)>B,\qquad
 F_{\mathrm{out}}=\widehat F-\hat v,\qquad
 \mathrm{cost}(F_{\mathrm{out}})\le B,\qquad
 |V(F_{\mathrm{out}})|=|V(\widehat F)|-1.
\]
If the critical component $S_t$ has a deactivated ancestor $D$, then additionally $\mu_{\hat v}=0$.
\end{lemma}
\begin{proof}
Each step follows a Growth merger $S=S_1\mathbin{\dot\cup}S_2$.  If adding $T_{S_1}^G$ exceeds the budget, we recurse in $S_1$.  Otherwise we add that tree and test its connecting edge to $S_2$.  If the edge causes the first strict budget violation, only its endpoint $v\in S_2$ is new, so $v$ is a leaf of the resulting forest $\widehat F$ and deleting $v$ restores the feasible forest.  If the edge is affordable, we recurse in $S_2$.  All added parts attach to one existing tree, so their cost is nondecreasing.  The strict crossing assumption and the finite Growth merger tree guarantee that the second alternative is eventually reached.  The initial entering edge is handled by the same argument.
For a deactivated ancestor $D\supseteq S_t$, the last conclusion follows from Lemma~\ref{lem:inactive-mu}, since $\hat v\in S_t$.
\end{proof}

%

\paragraph{Casewise forest selection (except EC-I).}
The following driver combines the historical search and the picking
step.  The casewise scan is specified in the paragraphs above: for
DC and DD it invokes \textsc{FindCritical} on the historically
inactive component; in EC-II, ED, EE-I, and EE-II it exposes
historical Growth pieces in the prescribed connection order.  A scan
returns a triple $(F_0,S_t,e)$ only if its last step is a rooted
attachment satisfying the preconditions of Algorithm~\ref{algo:enter-pick}
and the history certifies $S_t\subseteq D$ for a deactivated component $D$.
This latter check ensures the zero-residual conclusion used for the \textsc{Pick} deletion; it does not, by itself, establish the status of every other vertex excluded from a candidate forest.
At an unhandled pure connector exchange, the driver keeps the last
verified feasible candidate rather than asserting that a critical leaf
has been found.  This distinction is necessary because a two-tree
merger can change the component penalty by $-\lambda$.

\begin{algorithm}[htbp]
\caption{\textsc{Forest--Pick}$(\tau,F^+,F^-,\mathcal H)$}\label{algo:forest-pick}
\footnotesize
\textbf{Input:} An isolated tight-event type
$\tau\in\{\text{EC-II},\text{ED},\text{DC},\text{EE-I},\text{EE-II},\text{DD}\}$, a feasible limiting
forest $F^+$ with $\mathrm{cost}(F^+)\le B$, the alternative limiting forest $F^-$,
and Growth history $\mathcal H$.\\
\textbf{Output:} A verified feasible forest $F_{\mathrm{out}}$ and the retained
collection of over-budget witnesses $\mathcal W$.  EC-I is excluded. 
\begin{algorithmic}[1]
\State $\mathcal K\gets\{F^+\}$; $\mathcal W\gets\varnothing$;
\State $\mathcal J\gets\Call{CasewiseCriticalSearch}{\tau,F^+,F^-,\mathcal H}$;
\Comment{use active-child recursion inside inactive sets}
\For{each verified $(F_0,S_t,e)\in\mathcal J$}
  \If{no deactivated $D\in\mathcal L$ in $\mathcal H$ satisfies $S_t\subseteq D$}
     \State \textbf{continue}; \Comment{no zero-potential certificate}
  \EndIf
  \State $\mathcal K\gets\mathcal K\cup\{F_0\}$;
  \State $(F_{\mathrm{pick}},\widehat F,\hat v)
              \gets\Call{Enter--Pick}{F_0,S_t,e}$;
  \State $\mathcal K\gets\mathcal K\cup\{F_{\mathrm{pick}}\}$;
  \State $\mathcal W\gets\mathcal W\cup\{(F_{\mathrm{pick}},\widehat F,\hat v)\}$;
\EndFor
\State $F_{\mathrm{out}}\gets\arg\max_{F\in\mathcal K}\{|V(F)|:\mathrm{cost}(F)\le B\}$;
\State \Return $(F_{\mathrm{out}},\mathcal W)$;
\end{algorithmic}
\end{algorithm}

The casewise scan tests each connector exchange independently.
In EC-II and EE-II the scan starts with the entire feasible forest $F^+$; its already retained trees are not discarded. In EE-II, selecting $e_{AC}$ removes $e_{AB}$ when the latter belongs to the candidate,
followed by iterative pruning and a new budget test. Joining two retained
trees changes the component count by $-1$ and hence changes the cost by
the edge cost minus $\lambda$; only a one-tree attachment may enter
\textsc{Enter--Pick}. If no such critical attachment is verified,
\textsc{Forest--Pick} retains the known feasible forest.

For every Pick-derived candidate, $F_{\mathrm{pick}}=\widehat F-\hat v$
is feasible, whereas $\mathrm{cost}(\widehat F)>B$. The driver
returns the feasible candidate of maximum cardinality and records each
$(F_{\mathrm{pick}},\widehat F,\hat v)$ as an auxiliary witness.
A bound $|V(\widehat F)|\ge |V(F^*)|/2+1$ would suffice for a
2-approximation \emph{for that Pick branch}; such a bound is not yet
proved for general BFPC.

\paragraph{Output convention.}
EC-I directly returns feasible $F_E$. In the other listed cases,
Algorithm~\ref{algo:forest-pick} returns a verified feasible forest,
possibly $\widehat F-\hat v$ rather than its over-budget witness
$\widehat F$. Whether every connector-exchange case supplies a
suitable rooted extension, and whether the construction achieves
2-approximation, remain open.

\subsection{Performance Analysis}\label{sec:performance}
\paragraph{2-Approximation Analysis.}
Let $F^*$ be an optimal solution to an instance $I=(G,B,\lambda)$ of BFPC. The following lemma says if $\omega(F^*)=1$, then the forest $F$ computed by \textbf{APPROX}$(G,B,\lambda)$ is a 2-approximation solution.

\begin{lemma}\label{lem:original-single}
If $\omega(F^*)=1$, then for the forest $F$ computed by \textbf{APPROX}$(G,B,\lambda)$, it holds that
\[
  |V(F)|\ge \frac12|V(F^*)|.
\]
\end{lemma}
\begin{proof}
Note that $\omega(F^*)=1$, so $c(F^*)\le B-\lambda$. Also because the tree $T_{\mathrm{Paul}}$ computed by \textbf{APPROX}$(G,B,\lambda)$ at Line 1 is a 2-approximation of BMST with a budget $B-\lambda$. Therefore, $|V(T_{\mathrm{Paul}})|\ge\frac12 |V(F^*)|$. Combining this with $|V(F)|\ge |V(T_{\mathrm{Paul}})|$, the lemma is proved.
\end{proof}

In the following, we focus on $\omega(F^*)\ge2$, turning to prove the forest $F$ computed by \textbf{APPROX}$_{\ge2}(G,B,\lambda)$ is a 2-approximation solution of BFPC$_{\ge2}$, i.e., $|V(F)|\ge |V(F^*)|/2$. For this purpose, a feasible dual solution to~\eqref{dual-1} can be constructed as follows.

Based on the $\{y_{v,S}\}_{v\in S\subseteq V}$ and $\widehat\beta$ computed by the algorithm, set
\[
\mu_v=1-\sum_{S:v\in S}y_{v,S}\quad\text{for each }v\in V,\qquad
\alpha=\lambda\widehat\beta-\max_{\varnothing\ne T\subseteq V}\Bigl\{\sum_{S:T\subseteq S}\sum_{v\in S}y_{v,S}\Bigr\}.
\]
In the following, we shall use $v\sim F$ to denote that vertex $v$ is spanned by forest $F$. The following lemma is crucial for proving the 2-approximation. Recall that $\widehat F=F+\hat v$ satisfying $\mathrm{cost}(\widehat F)>B$, where $\hat v$ is the last vertex selected by procedure \textsc{Pick}.

\begin{lemma}\label{lem:original-key}
\[
\widehat\beta\,\mathrm{cost}(\widehat F)
\le 2\sum_{v\sim F}\sum_{S:v\in S}y_{v,S}+2\alpha.
\]
\end{lemma}
Its proof is deferred to later. We will next prove 2-approximation based on this lemma.

\begin{lemma}\label{lem:original-multi}
If $\omega(F^*)\ge2$, then for the $F$ computed by \textbf{APPROX}$_{\ge2}(G,B,\lambda)$, it follows that
\[
 |V(F)|\ge |V(F^*)|/2.
\]
\end{lemma}
\begin{proof}
Combining $\mu_v=1-\sum_{S:v\in S}y_{v,S}$ together with Lemma~\ref{lem:original-key}, we get
\begin{align*}
\widehat\beta\,\mathrm{cost}(\widehat F)
&\le2\sum_{v\sim F}\sum_{S:v\in S}y_{v,S}+2\alpha\\
&=2\sum_{v\sim F}(1-\mu_v)+2\alpha\\
&=2|V(F)|-2\sum_{v\sim F}\mu_v+2\alpha\\
&=2|V(F)|-2\sum_{v\in V}\mu_v+2\alpha,
\end{align*}
where the last equation holds by observing that for all $v\in V\setminus V(F)$, it has $\mu_v=0$, which means that the residual potential of $v$ is zero. The reason is as follows. At the end of the growth-phase of TPPD$(G,B,\lambda,\widehat\beta^-)$, an inactive vertex set $S\in\mathcal C$ is deactivated because all vertices contained in $S$ have their potentials reduced to zero. Because only vertices in an inactive leaf vertex set $S$ can be removed. So,
\begin{equation*}
\text{every vertex }v\not\sim F^-\text{ has zero residual potential.}
\end{equation*}
In particular, the vertex $\hat v$ excluded by the final \textsc{Pick} step belongs to $S_t\subseteq D$ for a deactivated historical set $D$, and hence $\mu_{\hat v}=0$ by Lemma~\ref{lem:inactive-mu}. The same reasoning applies to vertices removed by iterative pruning as part of a historical inactive component. For the equality above to hold for the whole output, every other excluded vertex must also have zero residual potential. The original inclusion $F^-\subseteq F$, when valid for the chosen case, is a sufficient way to justify this; it is not automatic under connector exchanges or replacement of retained trees.

Rearranging the expression, we obtain
\begin{align*}
|V(F)|&\ge \frac12\widehat\beta\,\mathrm{cost}(\widehat F)
+\sum_{v\in V}\mu_v-\alpha\\
&\ge \frac12\widehat\beta B+\sum_{v\in V}\mu_v-\alpha
\ge \frac{\mathrm{opt}_{\ge2}}{2}\ge |V(F^*)|/2,
\end{align*}
where the second inequality is because $\mathrm{cost}(\widehat F)\ge B$ and $\mu_v\ge0$, the third is by weak duality theory. Therefore, the lemma is proved.
\end{proof}

By combining Lemma~\ref{lem:original-multi} and Lemma~\ref{lem:original-single}, we establish the following full 2-approximation theorem.
\begin{theorem}\label{thm:original-bfpc}
\textbf{APPROX}$(G,B,\lambda)$ is a 2-approximation algorithm for BFPC.
\end{theorem}

\paragraph{The Proof of the Key Lemma~\ref{lem:original-key}.}
\begin{proof}[Proof of Lemma~\ref{lem:original-key}]
By the threshold lemma, $y^-_{v,S}=y^+_{v,S}$ for any $v\in S\subseteq V$. Denote $y_{v,S}=y^-_{v,S}=y^+_{v,S}$, $Y(S)=\sum_{v\in S}y_{v,S}$ and $Y(S)|_{U}=\sum_{v\in S\cap U}y_{v,S}$ for a vertex set $U$ with $S\cap U\neq\varnothing$.
Because each edge selected into $\widehat F$ is tight, we have
\begin{align}\label{eq:legacy-17}
\widehat\beta c(\widehat F)
&=\sum_{e\in E(\widehat F)}\widehat\beta c_e
=\sum_{e\in E(\widehat F)}\sum_{S:e\in\delta(S)}\sum_{v\in S}y_{v,S}\notag\\
&=\sum_{e\in E(\widehat F)}\sum_{S:e\in\delta(S)}Y(S)
=\sum_{S:\delta(S)\cap E(\widehat F)\neq\varnothing}|E(\widehat F)\cap\delta(S)|\,Y(S).
\end{align}
By dual solution construction, $\lambda\widehat\beta=\max_{\varnothing\ne T\subseteq V}\{\sum_{S:T\subseteq S}\sum_{v\in S}y_{v,S}\}+\alpha$. Further,
\begin{align}\label{eq:legacy-18}
\sum_{v\sim F}\sum_{S:v\in S}y_{v,S}
&=\sum_{S:S\cap V(F)\neq\varnothing}\sum_{v\in S\cap V(F)}y_{v,S}\notag\\
&=\sum_{S:S\subseteq V(F)}\sum_{v\in S\cap V(F)}y_{v,S}
+\sum_{\substack{S:S\cap V(F)\neq\varnothing\\S\not\subseteq V(F)}}\sum_{v\in S\cap V(F)}y_{v,S}\notag\\
&=\sum_{S:S\subseteq V(F)}Y(S)
+\sum_{\substack{S:S\cap V(F)\neq\varnothing\\S\not\subseteq V(F)}}Y(S)|_{V(F)}.
\end{align}

The value of $\alpha$ depends on the termination condition of the while-loop.

\paragraph{Case 1.} The while-loop terminates at $\max_{\varnothing\ne T\subseteq V}\{\sum_{S:T\subseteq S}\sum_{v\in S}y_{v,S}\}=\lambda\widehat\beta$.
The case implies $\alpha=0$. Let $\omega(\widehat F)=M$. Compare~\eqref{eq:legacy-17} and~\eqref{eq:legacy-18}; to prove the lemma, it suffices to prove that
\begin{equation}\label{eq:legacy-19}
\sum_{S:\delta(S)\cap E(\widehat F)\neq\varnothing}|E(\widehat F)\cap\delta(S)|Y(S)
+M\sum_{S:v^*\in S}Y(S)
\le 2\sum_{S:S\subseteq V(F)}Y(S)
+2\sum_{\substack{S:S\cap V(F)\neq\varnothing\\S\not\subseteq V(F)}}Y(S)|_{V(F)}.
\end{equation}
Denote by $\{y_{v,S}^{(i)}\}_{v\in S\subseteq V}$ the set of dual variables at the end of the $i$-th while-loop, let $Y^{(i)}(S)=\sum_{v\in S}y_{v,S}^{(i)}$ and $Y^{(i)}(S)|_U=\sum_{v\in S\cap U}y_{v,S}^{(i)}$. In the following, we prove~\eqref{eq:legacy-19} by induction on $i$. It trivially holds for $i=0$ because $y_{v,S}^{(0)}\equiv0$ for any $v\in S$. Assume that~\eqref{eq:legacy-19} holds for $i-1$, that is,
\begin{align}\label{eq:legacy-20}
&\sum_{S:\delta(S)\cap E(\widehat F)\neq\varnothing}|E(\widehat F)\cap\delta(S)|Y^{(i-1)}(S)
+M\sum_{S:v^*\in S}Y^{(i-1)}(S)\notag\\
&\qquad\le 2\sum_{S:S\subseteq V(F)}Y^{(i-1)}(S)
+2\sum_{\substack{S:S\cap V(F)\neq\varnothing\\S\not\subseteq V(F)}}Y^{(i-1)}(S)|_{V(F)}.
\end{align}
We shall prove that during the $i$-th iteration,
\begin{equation}\label{eq:legacy-21}
\text{the increase to the LHS of inequality~\eqref{eq:legacy-20} is no more than the increase to the RHS.}
\end{equation}

For this purpose, construct a contraction graph $H$ as follows. Denote by $\mathcal C^{(i)}$ the collection of vertex sets at the beginning of the $i$-th iteration of the while-loop having nonempty intersection with $\widehat F$. Contract every vertex set of $\mathcal C^{(i)}$ into a supernode of $H$, and $H$ consists of edges $e\in E(\widehat F)\cap\delta(C)$ for $C\in\mathcal C^{(i)}$. In the following, we shall use $C$ to denote both a vertex set in $\mathcal C^{(i)}$ and a supernode in $H$. Denote by $\deg_H(C)$ the degree of supernode $C$ in $H$. Let $\mathcal C_A,\mathcal C_I\subseteq\mathcal C^{(i)}$ be the subcollections of active and inactive vertex sets, respectively. Let
\[
\widetilde{\mathcal C}=\{C\in\mathcal C^{(i)}:C\cap V(F)\neq\varnothing,\ C\not\subseteq V(F)\}.
\]
The following claim reveals the structural features of $\widetilde{\mathcal C}$.

\noindent\textbf{Claim (Pick frontier).}
Let $S_t$ be the historical component passed to one call of \textsc{Pick}, and let $P=V(F)\cap S_t$ be the vertices retained by that call before the final vertex $\hat v$ is added. For the current Growth partition $\mathcal C^{(i)}$, define the \emph{Pick-induced boundary family}
\[
\widetilde{\mathcal C}^{\mathrm{Pick}}
=\{C\cap S_t:C\in\mathcal C^{(i)},\ (C\cap S_t)\cap P\neq\varnothing,\ (C\cap S_t)\not\subseteq P\}.
\]
Then $|\widetilde{\mathcal C}^{\mathrm{Pick}}|\le1$. Further, if $\widetilde{\mathcal C}^{\mathrm{Pick}}\neq\varnothing$, its unique member contains the last vertex $\hat v$ selected by \textsc{Pick}; if it meets $P$, it also contains the unique neighbor $v'\sim F$ adjacent to $\hat v$ in $\widehat F$.

\noindent\textbf{Proof of the Claim.}
Consider the binary merger tree recording the Growth history inside $S_t$. In each recursive call, \textsc{Pick} first examines the child containing the entry vertex. If that child's Growth tree already exceeds the budget, recursion enters it; otherwise the entire child is accepted and recursion continues along the merger edge into the other child. In the last call, the procedure adds only the vertex $\hat v$ by its entering edge.

List the leaves of this merger tree recursively in the same child-first order. The vertices accepted by \textsc{Pick} before $\hat v$ form a prefix, and $\hat v$ is the next vertex in this order. Every historical Growth component meeting $S_t$ is a subtree of the merger tree; consequently its intersection with $S_t$ occupies a contiguous block of this order. The components of a single Growth snapshot partition $S_t$ into disjoint blocks. Thus at most one block can meet both $P$ and $S_t\setminus P$. If such a block exists, it contains the next vertex $\hat v$.

If the block contains a vertex of $P$, the unique Growth-tree path from that vertex to $\hat v$ lies within the block. Since $\hat v$ is a leaf of $\widehat F$, the first edge on this path is the entering edge $\hat v v'$, so $v'$ lies in the block as well. This proves the stated Pick-frontier property. It does not assert $|\widetilde{\mathcal C}|\le1$ for the entire pruned forest: historical inactive leaf branches removed by \textsc{Prune-Phase} may create other partial components.

See Fig.~\ref{fig:legacy-claim} for an illustration, where $S_t$ is the last vertex set in the chain processed by \textsc{Pick}, and $\widetilde S$ is the last vertex set contained in $S_t$ that is added into $\widehat F$. Edges of $\widehat F$ and vertex sets of $\mathcal C^{(i)}$ are blackened. In the following, we mainly focus on the case when $\widetilde{\mathcal C}$ contains a unique vertex set $\widetilde C\in\mathcal C^{(i)}$. The case $\widetilde{\mathcal C}=\varnothing$ is easier and will be put at the end of the proof. The following observation is crucial to the analysis:
\begin{equation}\label{eq:legacy-22}
\begin{gathered}
\text{every component in $F^-$ contains at most one inactive vertex set}\\
\text{of $\mathcal L$ that is a leaf component.}
\end{gathered}
\end{equation}
\begin{figure}[htbp]
\centering
\includegraphics[width=.56\linewidth]{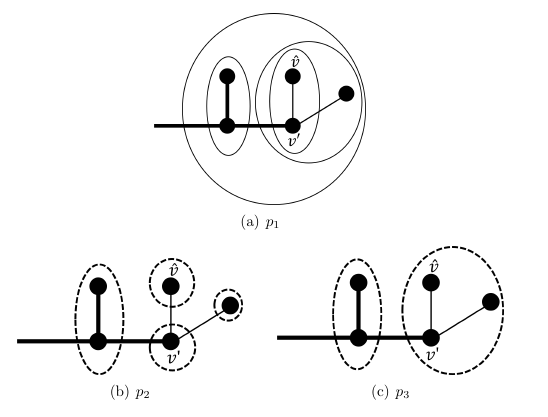}
\caption{Original illustration of the contracted Growth components and the last vertex $\hat v$ selected by \textsc{Pick}.}
\label{fig:legacy-claim}
\end{figure}
This is because all such vertex sets, except for those containing roots, are removed in the Prune-Phase. Since every component of $F^-$ contains exactly one root, we have observation~\eqref{eq:legacy-22}. Now, we continue to prove~\eqref{eq:legacy-21}.

Suppose in the $i$-th iteration of the while-loop, every variable in $\{Y(C)\}_{C\in\mathcal C_A}$ increases its value by $\varepsilon$. Then, the increase to the LHS of inequality~\eqref{eq:legacy-20} is
\begin{equation}\label{eq:legacy-23}
\sum_{C\in\mathcal C_A}|E(\widehat F)\cap\delta(C)|\varepsilon+M\varepsilon
=\varepsilon\sum_{C\in\mathcal C_A}\deg_H(C)+M\varepsilon.
\end{equation}
The increase in the RHS of~\eqref{eq:legacy-20} depends on whether $\widetilde C$ is active or not. We distinguish the two cases in the following.

\begin{itemize}
\item $\widetilde C\in\mathcal C_I$. In this case, the increase in the RHS is $2\varepsilon\sum_{C\in\mathcal C_A}1$. Combining this with~\eqref{eq:legacy-23}, to prove~\eqref{eq:legacy-21}, it suffices to prove
\begin{equation}\label{eq:legacy-24}
\sum_{C\in\mathcal C_A}\deg_H(C)+M\le2|\mathcal C_A|.
\end{equation}
Because graph $H$ is a forest with $M$ connected components, by the handshaking lemma, we have
\begin{equation}\label{eq:legacy-25}
\sum_{C\in\mathcal C^{(i)}}\deg_H(C)=2(|\mathcal C^{(i)}|-M).
\end{equation}
Note that $\widetilde C$ has degree one in $H$. This is because $\widehat F$ is obtained from $F^-$ by adding a chain of vertex sets, and the last one is contained in $\widetilde C$. Then by observation~\eqref{eq:legacy-22}, $H$ contains one inactive supernode $\widetilde C$ with degree one. The other $|\mathcal C_I|-1$ inactive supernodes have degree at least two in $H$. Therefore,
\begin{align*}
\sum_{C\in\mathcal C^{(i)}}\deg_H(C)
&=\sum_{C\in\mathcal C_A}\deg_H(C)+\sum_{C\in\mathcal C_I}\deg_H(C)\\
&\ge\sum_{C\in\mathcal C_A}\deg_H(C)+1+2(|\mathcal C_I|-1)\\
&=\sum_{C\in\mathcal C_A}\deg_H(C)+2|\mathcal C_I|-1.
\end{align*}
Combining this with~\eqref{eq:legacy-25},
\begin{equation}\label{eq:legacy-26}
2(|\mathcal C^{(i)}|-M)\ge\sum_{C\in\mathcal C_A}\deg_H(C)+2|\mathcal C_I|-1.
\end{equation}
Rearranging terms, we get
\[
\sum_{C\in\mathcal C_A}\deg_H(C)+M\le2|\mathcal C_A|-M+1\le2|\mathcal C_A|.
\]
Inequality~\eqref{eq:legacy-24} is proved, and thus~\eqref{eq:legacy-21} holds for $\widetilde C\in\mathcal C_I$.

\item $\widetilde C\in\mathcal C_A$. Compared with the case of $\widetilde C\in\mathcal C_I$, the difference is that the increase in the RHS of~\eqref{eq:legacy-20} is at least $2\varepsilon\sum_{C\in\mathcal C_A\setminus\{\widetilde C\}}1$, not $2\varepsilon\sum_{C\in\mathcal C_A}1$. This is due to the observation that the active vertex set $\widetilde C$ may contribute zero to the increase of the RHS, because in the for-loop of the growth algorithm, only one vertex $v'\in\widetilde C$ has its dual variable $y_{v',\widetilde C}$ increased. If $v'$ happens to be a vertex in $\widetilde C\setminus V(F)$, then the contribution will be zero.
So, to prove~\eqref{eq:legacy-21} in this case, it suffices to prove
\begin{equation}\label{eq:legacy-27}
\sum_{C\in\mathcal C_A}\deg_H(C)\le 2(|\mathcal C_A|-1).
\end{equation}
Another difference is that all inactive supernodes of $H$ have degree at least two. Using this observation, similarly to the derivation of~\eqref{eq:legacy-26}, we have
\[
2(|\mathcal C^{(i)}|-M)\ge\sum_{C\in\mathcal C_A}\deg_H(C)+2|\mathcal C_I|.
\]
Rearranging terms and because of $M\ge2$, we have
\[
\sum_{C\in\mathcal C_A}\deg_H(C)+M\le 2|\mathcal C_A|-M\le2(|\mathcal C_A|-1).
\]
Inequality~\eqref{eq:legacy-27} is proved, and thus~\eqref{eq:legacy-21} holds for $\widetilde C\in\mathcal C_A$.
\end{itemize}

\paragraph{Case 2.} The while-loop terminates at two active vertex sets. Under this case, $\widehat\beta\lambda=\alpha+\sum_{S:v^*\in S}\sum_{v\in S}y_{v,S}$ and $\omega(F)=2$. Compare~\eqref{eq:legacy-17} and~\eqref{eq:legacy-18}; to prove the lemma, it suffices to prove that
\begin{align}\label{eq:legacy-28}
&\sum_{S:\delta(S)\cap E(\widehat F)\neq\varnothing}|E(\widehat F)\cap\delta(S)|Y(S)
+2\Bigl(\alpha+\sum_{S:v^*\in S}Y(S)\Bigr)\notag\\
&\qquad\le2\Biggl(\sum_{S:S\subseteq V(\widehat F)}Y(S)
+\sum_{\substack{S:S\cap V(\widehat F)\neq\varnothing\\S\not\subseteq V(\widehat F)}}Y(S)|_{V(\widehat F)}\Biggr)+2\alpha.
\end{align}
It is equivalently to prove the following inequality,
\[
\sum_{S:\delta(S)\cap E(\widehat F)\neq\varnothing}|E(\widehat F)\cap\delta(S)|Y(S)
+2\sum_{S:v^*\in S}Y(S)
\le 2\Biggl(\sum_{S:S\subseteq V(\widehat F)}Y(S)+\sum_{\substack{S:S\cap V(\widehat F)\neq\varnothing\\S\not\subseteq V(\widehat F)}}Y(S)|_{V(\widehat F)}\Biggr).
\]
From the proof of Case 1, the above formula also holds when $\omega(\widehat F)=2$.

For case $\widetilde{\mathcal C}=\varnothing$, let $\widehat C\in\mathcal C^{(i)}$ be the vertex set containing $\hat v$. On the one hand, if $\widehat C$ is inactive, then the increase in the RHS of~\eqref{eq:legacy-20} is $2\varepsilon\sum_{C\in\mathcal C_A}1$ and $H$ contains one inactive supernode $\widehat C$ with degree one while the other $|\mathcal C_I|-1$ inactive supernodes have degree at least two in $H$. It can be considered exactly the same as $\widetilde C\in\mathcal C_I$. On the other hand, if $\widehat C$ is active, then the increase in the RHS of~\eqref{eq:legacy-20} is $2\varepsilon\sum_{C\in\mathcal C_A\setminus\{\widehat C\}}1$ because $\widehat C\cap V(F)=\varnothing$. Also because all inactive supernodes of $H$ have degree at least two, it can be considered exactly the same as $\widetilde C\in\mathcal C_A$.
In any case, property~\eqref{eq:legacy-21} holds, which leads to the validity of the lemma.
\end{proof}

\begin{conj}[Target guarantee]\label{thm:legacy-final}
The proposed approximation algorithm for BFPC achieves a factor of $2$ in polynomial time, provided that polynomial-time breakpoint localization and the remaining global dual-fitting argument can be established.
\end{conj}

\section{Application: A \texorpdfstring{$(3,1/2)$}{(3,1/2)}-Bicriteria Approximation for MaxSC}\label{sec003}
We recall the \emph{maximum sweep coverage} (MaxSC) setting. Mobile sensors travel at speed $a$ among points of interest (PoIs), which must be revisited within a period $t$.

\begin{definition}[Sweep cover]\label{def:sweep}
\normalfont
Consider a metric graph $G=(V,E,w)$, where each vertex represents a PoI. A vertex $v$ is called \emph{$t$-sweep-covered} if some mobile sensor visits $v$ at least once in every time interval of length $t$.
\end{definition}

\begin{definition}[Maximum Sweep Coverage (MaxSC)]\label{def:maxsc}
\normalfont
Given a metric graph $G=(V,E,w)$, a sweep period $t>0$, and $N$ mobile sensors moving at speed $a>0$, the goal is to design routes that cover as many vertices as possible under the $t$-sweep requirement.
\end{definition}

We next explain how a 2-approximation for BFPC would lead to a bicriteria approximation for MaxSC. The argument follows the original grouping-and-allocation approach: a forest groups the covered PoIs, and mobile sensors are allocated to traverse the corresponding groups periodically.

For a MaxSC instance with $N$ mobile sensors, speed $a$, and sweep period $t$, consider the BFPC instance with edge costs $c=w$, penalty $\lambda=at/2$, and budget $B=3Nat/2$. Let $F$ be any feasible forest returned by the assumed BFPC algorithm, with components $T_1,\ldots,T_M$. For each nontrivial component $T_i$, double its edges and shortcut the resulting Euler tour in the metric closure to obtain a closed tour $C_i$ such that
\begin{equation}\label{eq1017-1}
w(C_i)\le2w(T_i).
\end{equation}
Deploy $\max\{1,\lceil w(C_i)/(at)\rceil\}$ sensors evenly along $C_i$. One stationary sensor is assigned to each singleton component.

\begin{algorithm}[htbp]
\caption{Grouping and Allocation for MaxSC}\label{algo6}
\textbf{Input:} A metric graph $G=(V,E,w)$, a sweep period $t$, sensor speed $a$, and $N$ sensors.\\
\textbf{Output:} A sweep-coverage deployment.
\begin{algorithmic}[1]
\State Compute a BFPC forest $F=T_1\cup\cdots\cup T_M$ with $(B,\lambda)=(3Nat/2,at/2)$;
\For{$i=1,\ldots,M$}
  \If{$|V(T_i)|=1$}
    \State Assign one stationary sensor to the vertex in $T_i$;
  \Else
    \State Construct a closed tour $C_i$ by doubling and shortcutting $T_i$;
    \State Evenly deploy $\max\{1,\lceil w(C_i)/(at)\rceil\}$ sensors along $C_i$;
  \EndIf
\EndFor
\State \Return the resulting deployment.
\end{algorithmic}
\end{algorithm}

\begin{theorem}[Conditional bicriteria guarantee]\label{thm:maxsc-conditional}
If BFPC admits a polynomial-time 2-approximation algorithm, then the above grouping-and-allocation algorithm is a polynomial-time $(3,1/2)$-bicriteria approximation for MaxSC: it uses at most $3N$ sensors and sweep-covers at least half as many vertices as an optimal solution using $N$ sensors.
\end{theorem}
\begin{proof}
Let $V^*$ be the set of vertices sweep-covered by an optimal deployment of $N$ sensors. Over a time interval of length $t$, each sensor traces a walk of length at most $at$ visiting every PoI assigned to that sensor. In the metric closure, shortcutting repeated and previously covered vertices yields at most $N$ vertex-disjoint paths whose union covers $V^*$ and whose total length is at most $Nat$. These paths form a forest $F^*$ with $\omega(F^*)\le N$. Therefore,
\[
\mathrm{cost}(F^*)
\le Nat+\frac{at}{2}N
=\frac{3Nat}{2}=B.
\]
Hence the optimal BFPC forest under this budget spans at least $|V^*|$ vertices. By the assumed 2-approximation guarantee, the computed forest satisfies
\[
|V(F)|\ge\frac12|V^*|.
\]
Let $\mathcal S$ denote the sensors allocated to the components of $F$. By the doubling bound (\ref{eq1017-1}),
\begin{align*}
|\mathcal S|
&\le\sum_{i=1}^{M}\left(\frac{w(C_i)}{at}+1\right)\\
&\le\frac{2w(F)}{at}+M\\
&=\frac{2}{at}\left(w(F)+\frac{at}{2}M\right)\\
&=\frac{2}{at}\,\mathrm{cost}(F)
\le3N.
\end{align*}
Each vertex in a singleton component is visited continuously, while the periodic deployment along $C_i$ revisits each vertex within time $t$. Thus the returned deployment covers all vertices of $F$ using at most $3N$ sensors, as required.
\end{proof}

\section{Conclusion and Future Work}
We investigated BFPC using a truncated parameterized primal--dual
framework. Our results include a cost-preserving rooted reduction,
component-cap detection, affine structural-event times, local
pairwise-event relations, and a recursive critical-component search.
The adapted Pick routine returns a feasible forest by removing one
leaf $\hat v$ from an auxiliary over-budget forest $\widehat F$.
Synchronization at non-isolated crossings, efficient threshold localization, the
remaining connector-exchange cases, and the dual-fitting inequality
needed for 2-approximation remain open. A BFPC 2-approximation would
imply a $(3,1/2)$-bicriteria approximation for MaxSC.

\section*{Acknowledgements}
This research is supported in part by National Natural Science Foundation of China (U20A2068), Zhejiang Provincial Natural Science Foundation of China (LD19A010001).

\appendix
\section{An Edge--Cap Breakpoint Not Explained by Structural Ties}\label{app:edge-cap-example}
The following seven-vertex instance shows why E--C must be included in the comparison. Let
\[
 V=\{a_1,a_2,b_1,b_2,c_1,c_2,x\},\qquad
 \lambda=1,\quad B=5,
\]
with only the five edges
\[
 c(a_1a_2)=0.08,\quad c(b_1b_2)=0.10,\quad
 c(c_1c_2)=0.12,\quad c(xa_1)=\frac32,\quad
 c(xb_1)=\frac{11}{6}.
\]
At $\hat\beta=3/2$, the three short edges have formed the active components
$A=\{a_1,a_2\}$, $B'=\{b_1,b_2\}$, $C=\{c_1,c_2\}$.
The vertex $x$ deactivates at time $1$, and the AI edge $xa_1$ is selected at time $5/4$. The other edge becomes tight at
\[
 t_{xb_1}(\beta)=\frac53\beta-1,
 \qquad t_\mathrm{cost}(\beta)=\beta.
\]
They meet at $\hat\beta=3/2$. For $\beta<3/2$ sufficiently close to the breakpoint, $xb_1$ is selected first, joins two active components and reduces $Q$ to two. Its pruned forest has all seven vertices and
\[
 \mathrm{cost}(F_E)=0.08+0.10+0.12+\frac32+\frac{11}{6}+2
 =\frac{169}{30}>B.
\]
For $\beta>3/2$ sufficiently close, the cap stops growth before $xb_1$ becomes tight. Reverse pruning removes $x$ and yields three two-vertex trees, of cost
\[
 \mathrm{cost}(F_C)=0.08+0.10+0.12+3=3.30<B.
\]
Thus $F_E=F_C\cup\{xa_1,xb_1\}$ and the budget change is caused solely by E--C. At this breakpoint there is no simultaneous E--E, E--D or D--D event. This does not preclude comparing different parameters under either fixed cap tie rule.

\begin{figure}[htbp]
\centering
\begin{tikzpicture}[scale=.85, every node/.style={font=\small}]
 \tikzset{v/.style={circle,draw=teal!65!black,fill=teal!8,minimum size=6mm},
          ste/.style={line width=1.2pt,draw=orange!85!black}}
 \node[v](a1) at (0,1){$a_1$};\node[v](a2) at (0,0){$a_2$};
 \node[v](b1) at (3,1){$b_1$};\node[v](b2) at (3,0){$b_2$};
 \node[v](c1) at (6,1){$c_1$};\node[v](c2) at (6,0){$c_2$};
 \node[v,draw=orange!80!black,fill=orange!12](x) at (1.5,-1.2){$x$};
 \draw[thick](a1)--node[left]{$0.08$}(a2);
 \draw[thick](b1)--node[right]{$0.10$}(b2);
 \draw[thick](c1)--node[right]{$0.12$}(c2);
 \draw[ste](x)--node[pos=.30,left,fill=white,inner sep=1pt]{$3/2$}(a1);
 \draw[ste](x)--node[pos=.35,right,fill=white,inner sep=1pt]{$11/6$}(b1);
\end{tikzpicture}
\caption{A seven-vertex E--C budget breakpoint at $\hat\beta=3/2$.}
\label{fig:cap-example}
\end{figure}
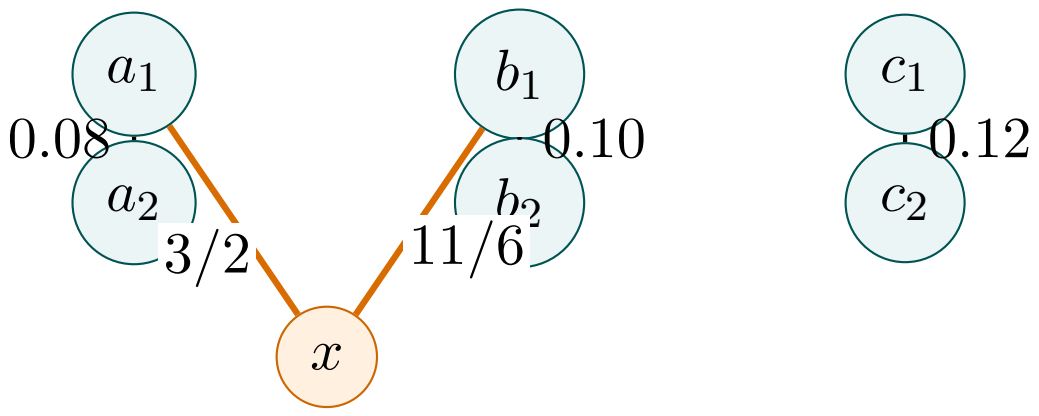

\section{Direct Output at a Terminal Edge--Cap Crossing}
\label{app:direct-edge-pick}
In EC-I, $\mathrm{cost}(F_E)\le B<\mathrm{cost}(F_C)$ and the algorithm returns
$F_E$ without applying $\mathsf{Pick}$.  Budget feasibility is
immediate.  A quantitative coverage bound for this branch
requires the BFPC dual-fitting argument, which has not yet been
established; the approximation proof is therefore intentionally
left open rather than asserted here.

\end{document}